\documentclass{arxiv}

\title{Sensitivity of wall-pressure sensors in separated flow over a cone flare at Mach 6}

\author{Curtis Haas\aff{1} 
\and Tamer A.\,Zaki\aff{1,2}}

\affiliation{\aff{1}Department of Mechanical Engineering, Johns Hopkins University,
Baltimore, MD 21218, USA
\aff{2}Department of Applied Mathematics \& Statistics, Johns Hopkins University,
Baltimore, MD 21218, USA}

\corresau{Tamer A. Zaki, \email{t.zaki@jhu.edu}}

\begin{document}

\maketitle

%===================================
\begin{abstract}

Wall-pressure sensors are widely adopted to measure boundary-layer disturbances in hypersonic flows. In addition to providing local information, the sensor signal can also1 be adopted in data assimilation to predict the upstream disturbances. This utility relies on the spatio-temporal domain of dependence of the sensor. We use adjoint-variational methods to develop a theoretical framework for sensor sensitivity to upstream disturbances in terms of the spatial support and frequency content, and apply it to a Mach 6 flow over a cone-flare geometry with flare-induced separation and reattachment shocks. Sensors in the upstream attached boundary layer are found to be highly effective at capturing Mack's second-mode instability, while sensors placed within the separation bubble have additional sensitivity to low-frequency disturbances that go undetected by upstream sensors and are thus necessary for accurate flow reconstruction. The extent of the separation bubble has a significant effect on the sensitivity of sensors placed within separation. The separation and reattachment shocks are found to modify which free-stream modes (acoustic, entropic, vortical) can be detected by sensors placed downstream of the shocks, further altering the sensitivity relative to sensors placed in the upstream attached flow. We also identify localized regions of low sensitivity within the separation bubble, where sensors fail to detect disturbances at specific frequencies. These regions are connected to the excitation of higher acoustic modes within the separation bubble in the forward dynamics. These results demonstrate the utility of this framework for quantifying sensor observability, with direct implications for experimental sensor placement and data assimilation.

\end{abstract}

%===================================
\section{Introduction} \label{sec:introduction}
%===================================

During high-speed flow experiments, wall-pressure sensors provide valuable data. Maximizing the value of these measurements, particularly for studying the underlying flow dynamics, is desirable. The interpretation of sensor data, for example using data assimilation \citep{Zaki2025_AnnualReview}, depends critically on the sensor sensitivity to the flow events that precede the measurements. In data assimilation, the measured signal is not simply a snapshot of the flow at the sensor, but rather the outcome of the complex, earlier-in-time flow dynamics that evolved to that point. If a sensor is not sensitive to a disturbance, then that disturbance will go undetected by the sensor and potentially relevant physics can be missed. The sensitivity depends strongly on sensor location, particularly in non-parallel flows with shock-boundary layer interactions and separation bubbles. Thus, understanding the relationship between sensor location and its sensitivity is essential for reliably interpreting wall-pressure measurements and designing effective data-assimilation strategies, which can only be effective if the measurements are sensitive to the control parameters. In this work, we demonstrate that the separation bubble that forms in high-speed flow over a cone-flare geometry significantly modifies the sensor sensitivity to upstream and earlier-in-time flow disturbances, in terms of the spectral content, spatial support, and composition. 

Considerable research effort has been dedicated to understanding high-speed boundary-layer dynamics and how perturbations develop before they are measured experimentally \citep{Fedorov2011_AnnualReview, Schneider_FlightData, Stenson_hypersonic_stability}. The nature of boundary-layer disturbance evolution depends strongly on the amplitude of the external forcing environment and the associated receptivity problem \citep{MA_ZHONG_2003}. When external forcing amplitudes are large, bypass mechanisms must be considered. However, in many hypersonic flight and ground-test conditions, external noise is sufficiently small in amplitude such that the early boundary-layer response is accurately explained by linear mechanisms. These mechanisms include transient growth and exponential eigenmode growth. The latter is commonly dominated at hypersonic speeds by the high-frequency instability conventionally known as Mack’s second mode \citep{mack1984LST}, although this terminology does not necessarily correspond to a distinct normal mode in the mathematical sense \citep{Fedorov_Terminology}.

Linear stability theory (LST) has been the primary tool for characterizing the small-amplitude, modal-growth regime \citep{mack1984LST, Malik1989_transition}. However, LST's locally parallel-flow assumption limits its applicability once non-parallel effects are introduced.
The parabolized stability equations (PSE) address weakly non-parallel flows by allowing streamwise variations in the mean flow and disturbance shape, although their validity remains limited in strongly nonparallel regions, such as recirculation bubbles \citep{Herbert_PSE_annualReview}. Extensions of PSE account for nonlinear effects \citep{Bertolotti_Herbert_Spalart_1992} and enable analysis over complex geometries, such as the BOLT flight-test geometry \citep{Moyes_Reed_Complex_PSE}.  
More recently, the one-way Navier-Stokes (OWNS) equations have been developed to address known limitations of PSE in flows involving multiple interacting downstream modes or non-modal growth \citep{Towne_PSEcritical, Kamal_OWNS}. However, even with nonlinear extensions, OWNS remains a reduced one-way marching formulation and therefore has limited predictive capability in separated flows, where upstream influence, recirculation dynamics, and global instability can be important.
Direct numerical simulation (DNS) captures the full non-parallel and nonlinear evolution of disturbances through such regions, and therefore remains the highest-fidelity approach despite its significant computational cost, as demonstrated in recent studies of axisymmetric geometries \citep[e.g.][]{Sivasubramanian2015, Hader_Fasel_2019}. 

Even at the higher fidelity offered by DNS, persistent discrepancies remain between numerical predictions and experimental measurements \citep{schneider2015}. 
Such inconsistencies also arise in facility-to-facility experimental comparisons, such as the recent wind tunnel tests performed at the University of Arizona and ONERA \citep{Threadgill_Tunnel_Noise_Spectra}. Despite having similar free-stream noise magnitudes, a traditional metric used for noise quantification in wind tunnels, the two facilities observed significant differences in the flow behavior around separation and reattachment. This was later attributed to the distinct frequency content in the free-stream noise due to the different nozzle lengths used, underscoring that noise amplitude alone is an incomplete metric for characterizing a facility's disturbance environment. Even within a single, well-instrumented campaign, sensor placement can critically limit what disturbances are detected. For example, the recent BOLT flight test found that insufficient azimuthal sensor spacing caused key instability features to be missed for segments of the flight due to the highly localized nature of these disturbances \citep{McKiernan_BOLT}. These persistent discrepancies, spanning theory, simulation, and experiment, underscore the need for a rigorous framework to determine which disturbances can, and can not, be inferred from a given sensor. 

Recently, there has been significant interest in trying to align simulations with experimental results in high-speed flows using data assimilation.  
The basic idea is to start from experimental measurements and solve the inverse problem to find the input parameters for simulations such that the simulations reproduce the measurements. This alignment is achieved by defining a cost function based on the difference between the experimental measurements and their numerical estimates that is then minimized. Often, a key challenge in such problems is to efficiently calculate or approximate the gradient of the cost function \citep{mons2016_reconstruction}. 

Success of data assimilation depends on the sensitivity of measurements to the computational control parameters. This dependence is made explicit in adjoint-based methods, such as four-dimensional variational (4DVar, for variations in space-time) data assimilation, which has been adopted extensively in incompressible flows, for example behind cylinders \citep{Gronskis2013} and in turbulent channels \citep{Wang2021_stateEstimation}. 
Another widely used strategy is ensemble variational (EnVar) data assimilation \citep{Wang_Ensemble_DA}, such as the approach introduced for high-speed flows by \citet{buchta2021_observation} on a Mach 4.5 flat plate. This method has been successfully applied to real experimental measurements of Mach 6 flow over both a straight cone \citep{buchta2022_cone} and cone-flare geometry \citep{Morra_coneflare}. In the latter case, it was determined that accurate data assimilation was only possible if sensors within the flare-induced separation were used, which suggests that sensors placed within separation capture information regarding certain flow disturbances that can not be discovered from other sensors but are essential for accurate flow reconstruction. 

These results motivate the study of the sensor domain of dependence (DOD), defined by \citet{wang2025DOD} as the set of flow perturbations at an earlier time that can be detected by the sensor at the measurement time. Their work examined the DOD of wall-pressure measurements in Mach 4.5 flow over a flat plate, in the form of all initial perturbations that can influence the measurement. The analysis revealed that the DOD has contributions from boundary-layer and free-stream perturbations, with the boundary-layer DOD dominated by the unstable first and second Mack modes. The present work extends the DOD framework to include sensitivity to inflow disturbances, which is more relevant to data assimilation of spatial problems where the inflow condition is the primary unknown. We then apply the DOD framework to Mach 6 flow over a cone-flare, where shocks, shock-boundary layer interactions, and reverse-flow regions modify the sensor sensitivity. 

The remainder of this paper is organized as follows. The theory is presented in \S\ref{sec:Theory} starting from the governing equations (\S\ref{sec:GoverningEquations}) and then developing the adjoint-variational framework for characterizing sensor sensitivity to inflow disturbances (\S\ref{sec:sensorDOD}). We then introduce the geometry and the two base states considered in this study, which differ in the extent of the flare-induced separation bubble (\S\ref{sec:flowConfig}). We examine the sensitivity of wall-pressure probes in Mach 6 flow over the cone-flare geometry in \S\ref{sec:Results}. 
We first quantify the contributions of free-stream disturbances in the presence of the separation and reattachment shocks (\S\ref{sec:FreestreamSensitivity}), followed by the spectral and spatial structure (\S\ref{sec:BoundaryLayerSensitivity}). In \S\ref{sec:Separation_Sensitivity}, we extend this analysis throughout the separation bubble to map regions of high and low sensitivity (\S\ref{sec:lowSensitivityRegions}), and connect the emergence of these low-sensitivity regions to the excitation of higher-order acoustic modes in the forward dynamics (\S\ref{sec:separationForwardDyanmics}). Finally, \S\ref{sec:Conclusion} summarizes our findings and their implications for sensor placement and data-assimilation strategies in separated high-speed flows.

%===================================
\section{Theoretical formulation}\label{sec:Theory}
%===================================

%-----------------------------------
\subsection{Governing equations}\label{sec:GoverningEquations}
%-----------------------------------

The flow is governed by the compressible Navier-Stokes equations. We assume a calorically perfect gas and solve the non-dimensionalized equations in Cartesian coordinates,
\begin{gather}
    \frac{\partial \rho}{\partial t} + \frac{\partial (\rho u_j)}{\partial x_j} = 0, \label{eq:NS1} \\
    \frac{\partial (\rho u_i)}{\partial t} + \frac{\partial}{\partial x_j} (\rho u_i u_j) = - \frac{\partial p}{\partial x_i} + \frac{\partial \tau_{ij}}{\partial x_j}, \label{eq:NS2}\\
    \frac{\partial E}{\partial t} + \frac{\partial}{\partial x_j} [u_j (E+p)] = \frac{\partial}{\partial x_j} (u_i \tau_{ij} ) + \frac{\partial}{\partial x_j} \left( \kappa \frac{\partial T}{\partial x_j} \right) \label{eq:NS3}, 
\end{gather}
along with the equation of state,
\begin{equation}
    p = \rho R T. \label{eq:NS4}
\end{equation}
Here, $\rho = \rho^{\star}/\rho^{\star}_e$ is the non-dimensional density, $u_i = u_i^{\star}/a^{\star}_e$ is the $i$-th component of the velocity, $p = p^{\star}/(\rho^{\star}_e {a^{\star}_e}^2)$ is the pressure, and $T = T^{\star}/([\gamma-1] T^{\star}_e)$ is the temperature. The total energy is given as $E = p/(\gamma-1) + 0.5 \rho u_i u_i$. The thermal heat conductivity is given by $\kappa$ and $R$ is the gas constant. The ratio of specific heat is  $\gamma = 1.4$. The viscous stress tensor is given by 
\begin{equation}\label{eq:stressTensor}
    \tau_{ij} = \frac{1}{\Rey} \mu \left( \frac{\partial u_i}{\partial x_j} + \frac{\partial u_j}{\partial x_i} \right) + \frac{1}{\Rey} \left(\mu_b - \frac{2}{3}\mu \right)\frac{\partial u_k}{\partial x_k} \delta_{ij},
\end{equation}
where the viscosity follows a power law fit to experimental data with exponent $0.8497$. The variables are nondimensionalized using the edge conditions given in table \ref{tab:referenceQuantities}. The Reynolds number is defined as $\Rey = \rho^{\star}_{e} a^{\star}_e L^{\star}/\mu^{\star}_e$ using the edge speed of sound $a_e^\star$ and the reference length scale $L^{\star} = 1 ~[m]$.

The state vector can be expressed in terms of either the conservative variables, $\boldsymbol{s} (\boldsymbol{x},t) = [\rho, \rho u_1, \rho u_2, \rho u_3 ,E] ^{\top}$, or the primitive variables, $\boldsymbol{q}(\boldsymbol{x},t) = [\rho, u_1, u_2, u_3 ,T ] ^{\top}$. Our numerical solutions are obtained using the conserved form of the state vector, but we adopt the primitive state in our analysis for ease of presentation. The governing equations (\ref{eq:NS1} - \ref{eq:NS4}), including a boundary forcing term to prescribe incoming disturbances, can be written in operator form as
\begin{equation}\label{eq:NonlinearOperator}
    \frac{\partial \boldsymbol{q}(\boldsymbol{x},t)}{\partial t} - \mathcal{N} (\boldsymbol{q}(\boldsymbol{x},t)) = \mathcal{B}_{\Gamma} \boldsymbol{c}(\boldsymbol{x}_{\Gamma},t).
\end{equation}
Here, $\mathcal{N}$ is the nonlinear Navier-Stokes operator and $\boldsymbol{c}(\boldsymbol{x}_{\Gamma},t)$ is a forcing term that prescribes boundary disturbances, with $\boldsymbol{x}_{\Gamma}\in\Gamma$ denoting a point on the domain boundary. The operator $\mathcal{B}_{\Gamma}$ maps this boundary-defined quantity to the corresponding forcing term in the full state equation.

The behavior of small-amplitude perturbations can be examined by first decomposing the state and boundary disturbance vectors into a base state and a perturbation:
\begin{gather}
    \boldsymbol{q}(\boldsymbol{x},t) = \boldsymbol{q}_B (\boldsymbol{x},t) + \delta \boldsymbol{q}(\boldsymbol{x},t),  \\
    \boldsymbol{c}(\boldsymbol{x}_{\Gamma},t) = \boldsymbol{c}_B (\boldsymbol{x}_{\Gamma},t) + \delta \boldsymbol{c}(\boldsymbol{x}_{\Gamma},t).
\end{gather}
Assuming that the perturbations are small relative to the base state, we can linearize equation (\ref{eq:NonlinearOperator}) around the base state to obtain the linearized Navier-Stokes equations which govern the evolution of the perturbations. The linearized equations are given in operator form as, 
\begin{equation}\label{eq:LinearOperatorEqn}
    \Big[\frac{\partial}{\partial t} - \boldsymbol{L} \Big] \delta \boldsymbol{q}(\boldsymbol{x},t) = \mathcal{B}_{\Gamma} \delta \boldsymbol{c}(\boldsymbol{x}_{\Gamma},t). 
\end{equation}
Here, $\boldsymbol{L} = \frac{\partial \mathcal{N}}{\partial \boldsymbol{q}}$ is the Jacobian of the full nonlinear operator $\mathcal{N}$, and its coefficients are determined from the time-dependent base state $\boldsymbol{q}_B$.

Solutions to equation (\ref{eq:LinearOperatorEqn}) can be written using the propagator associated with the operator $\left[\frac{\partial}{\partial t} - \boldsymbol{L}\right]$. The propagator, denoted $\mathcal{L}(t_1,t_2)$, advances the state from time $t_1$ to $t_2$. Starting from an initial perturbation $\delta \boldsymbol{q}(\boldsymbol{x},0)$, the evolved perturbation vector that satisfies equation (\ref{eq:LinearOperatorEqn}) is given by,
\begin{equation}\label{eq:evolvedDisturbance}
    \delta \boldsymbol{q}(\boldsymbol{x},t) = \mathcal{L} (0,t) \delta \boldsymbol{q}(\boldsymbol{x},0) + \int_0^t \mathcal{L}_{\Gamma} (s,t) \delta \boldsymbol{c} (\boldsymbol{x}_{\Gamma},s)~ds.
\end{equation}
The first term in equation (\ref{eq:evolvedDisturbance}) captures the evolution of the initial disturbance. The second term accounts for any time-dependent boundary disturbances and utilizes the boundary propagator, $\mathcal{L}_{\Gamma}(t_1,t_2)$, which maps boundary disturbances at time $t_1$ to the full state at time $t_2$ \citep{Haine2025}. 

\begin{table}
  \centering
  \begin{tabular}{lccccccccc}
    &
    $\rho$ & 
    $p$ & 
    $\Theta$ &
    $a$ & 
    $U$ & 
    $M$ & 
    $\mu$&
    $Re_{a}/L$&
    $Pr$\\
    &
    $\mathrm{[kg/m^3]}$ & 
    $\mathrm{[Pa]}$ & 
    $\mathrm{[K]}$ & 
    $\mathrm{[m/s]}$ & 
    $\mathrm{[m/s]}$ & 
     & 
    $\mathrm{[kg\! \cdot \! s/m]}$ &
    $\mathrm{[1/m]}$\\[0.5em]
     Stagnation $(\cdot)_{0}$ &
     $5.28$  & 
     $1.35\! \times \! 10^{6}$&
     $890$&
     $598$&
     --- &
     ---&
     ---&
     ---&
     ---\\
     Free-stream $(\cdot)_{\infty}$&
     $2.74 \! \times \! 10^{-2}$  & 
     $855$&
     $109$&
     $209$&
     $1253$&
     $6.00$&
     $7.57 \! \times \! 10^{-6}$&
     $7.56 \! \times \! 10^{5}$&
     ---\\
     Edge $(\cdot)_{e}$&
     $3.74 \! \times \! 10^{-2}$  & 
     $1321$&
     $123$&
     $222$&
     $1242$&
     $5.59$&
     $8.41 \! \times \! 10^{-6}$&
     $9.88 \! \times \! 10^{5}$&
     0.72\\
  \end{tabular}
  \caption{The stagnation and free-stream conditions upstream of the leading-edge shock chosen to match the experiment \citep{butler2022_coneflare} along with the boundary-layer edge conditions computed using the Taylor-Maccoll procedure which are used as the reference quantities for nondimensionalization.}
  \label{tab:referenceQuantities}
\end{table}

\begin{table}
  \centering
  \begin{tabular}{lcccccccc}
   Sensor & $s_1$ & $s_2$ & $s_3$ & $s_4$ & $s_5$ & $s_6$ & $s_7$ \\[0.5em]
   Location, $x_{w}$ $\quad$ & $~0.3248~$ & $0.3517~$ & $0.3796~$ & $0.3975~$ & $0.4133~$ & $0.4203~$ & $0.4317~$\\
  \end{tabular}
  \caption{Location of the experimental sensors along the $x$-axis. }
  \label{tab:sensorLocations}
\end{table}
%-------------------------------------------
\subsection{Sensor domain of dependence }\label{sec:sensorDOD}
%-------------------------------------------

Flow disturbances evolve in space and time, and can be detected by sensors placed at discrete positions in the flow. However, disturbances can also go undetected depending on the sensor modality, location, and measurement time. In experiments and in flights, measurements often include the pressure at discrete locations along the wall of the test or flight article, or the surface temperature or heat flux. Analogous observations can be extracted from numerical simulations by applying a measurement operator to the flow state. 
For some general vector of measurements $\boldsymbol{m}$, the measurement operator $\mathcal{M}$ is defined such that $\boldsymbol{m} = \mathcal{M}(\boldsymbol{q}(\boldsymbol{x},t))$. 
In the present work, the measurement of interest is a scalar pressure measurement at a specific measurement location $\boldsymbol{x}_m$ and measurement time $t_m$. In this case, the measurement operator is,
\begin{align}
    m &= \mathcal{M}(\boldsymbol{q} (\boldsymbol{x},t )) \nonumber \\
    &= \int \int  p(\boldsymbol{x},t)  \delta (\boldsymbol{x} - \boldsymbol{x}_m) \delta(t-t_m)  d \boldsymbol{x} dt.
\end{align}
We define two inner products: the spatial inner product and the space-time inner product,
\begin{align}
    \langle \delta \boldsymbol{q}_1, \delta \boldsymbol{q}_2 \rangle &= \int_{\boldsymbol{x}} \delta \boldsymbol{q}_1^{\top} \boldsymbol{\Xi} \delta \boldsymbol{q}_2~ d \boldsymbol{x}, \label{eq:innerProd2}\\
    (\delta \boldsymbol{q}_1, \delta \boldsymbol{q}_2 ) &= \int_t \int_{\boldsymbol{x}} \delta \boldsymbol{q}_1^{\top} \boldsymbol{\Xi} \delta \boldsymbol{q}_2~ d \boldsymbol{x} dt. \label{eq:innerProd1}
\end{align}
The weight matrix $\boldsymbol{\Xi}$ is defined according to Chu's energy norm \citep{chu1965_energy} and is a diagonal matrix composed of base-state quantities,
\begin{equation} \label{eq:EnergyNormWeight} 
    \boldsymbol{\Xi}(\mathbf{x},t) = \frac{1}{2} \begin{bmatrix}
        R \frac{T_B}{\rho_B}  & 0 & 0 & 0 & 0 \\
        0 & \rho_B & 0 & 0 & 0 \\
        0 & 0 & \rho_B & 0 & 0 \\
        0 & 0 & 0 & \rho_B & 0 \\
        0 & 0 & 0 & 0 & \frac{1}{\gamma} \frac{\rho_B}{T_B}
    \end{bmatrix}.
\end{equation}
Using the Fréchet derivative, the variation in the measurement is given by,
\begin{equation}\label{eq: MeasurementVariation1}
    \delta m =  \left( \frac{\mathcal{D} \mathcal{M}}{\mathcal{D} \boldsymbol{q}}, \delta \boldsymbol{q} (\boldsymbol{x}, t) \right).
\end{equation}
The term $\mathcal{D} \mathcal{M}/\mathcal{D} \boldsymbol{q}$ in equation (\ref{eq: MeasurementVariation1}) is the measurement kernel, which depends on the measurement of interest \citep{wang2025DOD}. The measurement kernel also depends on the choice of inner product. For a pressure measurement using the inner product defined by equation (\ref{eq:innerProd1}), this kernel is given by, 
\begin{equation} \label{eq:MeasurementKernel}
    \frac{\mathcal{D} \mathcal{M}}{\mathcal{D} \boldsymbol{q}} = 2 \left[\rho_B, 0,0,0,(\gamma-1) T_B \right]^{\top} \delta (\boldsymbol{x} - \boldsymbol{x}_m) \delta (t-t_m).
\end{equation}

Substituting the expression (\ref{eq:evolvedDisturbance}) for the evolved perturbation field into equation (\ref{eq: MeasurementVariation1}), we can express the variation of the measurement as the sum of contributions from the perturbations to the initial condition and from the boundary,
\begin{align}\label{eq: measurementVariation_SpatialTemporalInnerProd}
    \delta m &=  \left(\frac{\mathcal{D} \mathcal{M}}{\mathcal{D} \boldsymbol{q}}, \mathcal{L} (0,t) \delta \boldsymbol{q} (\boldsymbol{x}, 0) \right) +\left(\frac{\mathcal{D} \mathcal{M}}{\mathcal{D} \boldsymbol{q}}, \int_0^{t} \mathcal{L}_{\Gamma} (s,t) \delta \boldsymbol{c} (\boldsymbol{x}_{\Gamma}, s) ds \right)
\end{align}
Equation (\ref{eq: measurementVariation_SpatialTemporalInnerProd}) can equivalently be expressed in terms of the spatial inner product (\ref{eq:innerProd2}), 
\begin{align}\label{eq: measurementVariation_SpatialInnerProd}
    \delta m &=  \left\langle \left(\frac{\mathcal{D} \mathcal{M}}{\mathcal{D} \boldsymbol{q}}\right)_{t_m}, \mathcal{L} (0,t_m) \delta \boldsymbol{q} (\boldsymbol{x}, 0) \right\rangle + \int_0^{t_m} \left\langle \left(\frac{\mathcal{D} \mathcal{M}}{\mathcal{D} \boldsymbol{q}}\right)_{t_m}, \mathcal{L}_{\Gamma} (s,t_m) \delta \boldsymbol{c} (\boldsymbol{x}_{\Gamma}, s) \right\rangle ds,
\end{align}
where $ \left({\mathcal{D} \mathcal{M}}/{\mathcal{D} \boldsymbol{q}}\right)_{t_m} = \int_t ({\mathcal{D} \mathcal{M}}/{\mathcal{D} \boldsymbol{q}}) dt $.
The measurement sensitivity to perturbations of the initial condition was explored for a Mach 4.5 flat-plate boundary layer flow by \citet{wang2025DOD}. Here, we extend their work to include the influence of boundary disturbances, which provides a framework more closely aligned with data assimilation problems in spatially developing flows.

\begin{figure}
\centering
\includegraphics[width=0.9\textwidth]{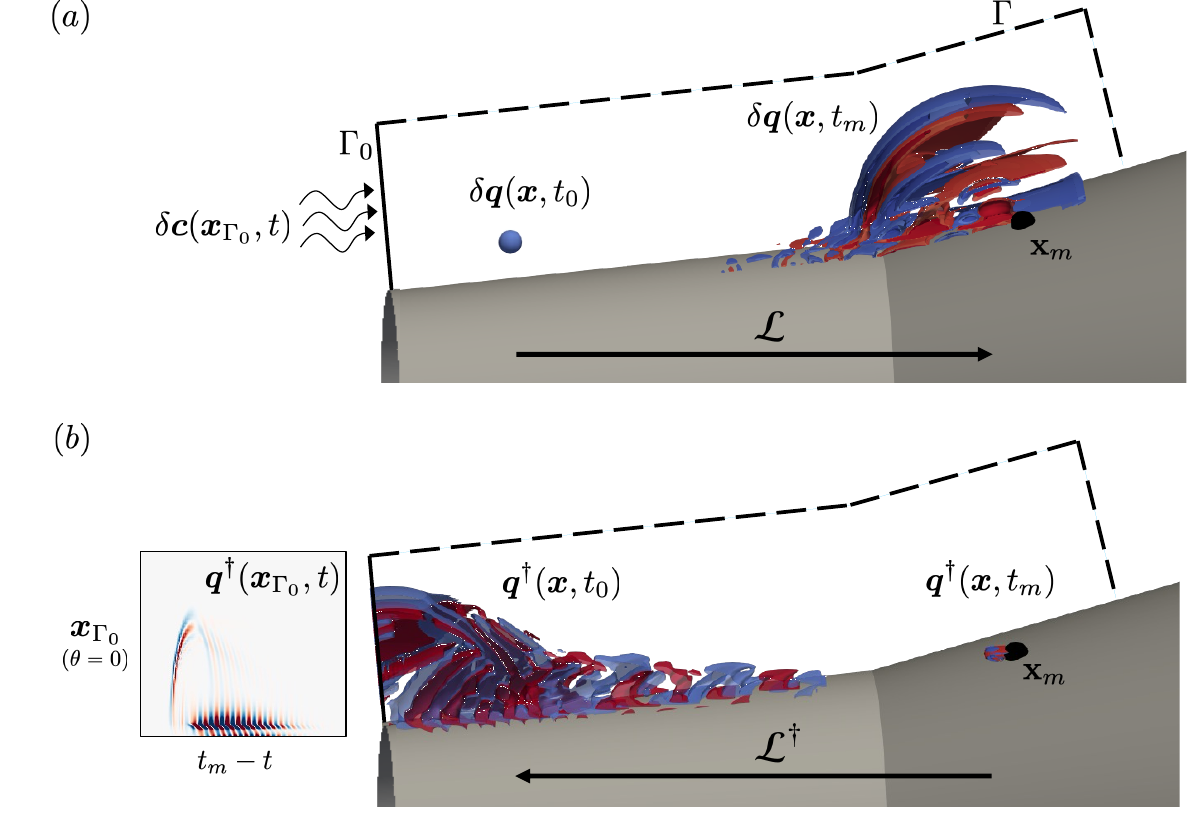}
\caption{(a) The forward perspective of measurement sensitivity where an initial perturbation, $\delta \boldsymbol{q}(\boldsymbol{x},t_0)$, and an unsteady inflow perturbation, $\delta \boldsymbol{c}(\boldsymbol{x}_{\Gamma_0},t)$, are evolved forward in time by the forward propagator, $\mathcal{L}$, and the combined response is measured at the sensor location, $\boldsymbol{x}_m$. The domain boundary, $\Gamma$, is marked by the dashed black lines, while the inflow boundary, $\Gamma_0 \subset \Gamma$, is marked by the solid black line. (b) The adjoint back-in-time perspective of measurement sensitivity where an adjoint pulse at the measurement location is evolved backward in time using the adjoint propagator, $\mathcal{L}^{\dag}$, to determine the sensor sensitivity. The sensitivity to an initial perturbation at time $t_0$ is given by $\boldsymbol{q}^{\dag}(\boldsymbol{x}, t_0)$. The sensitivity to inflow perturbations is given by the time-dependent adjoint field restricted to the inflow, $\boldsymbol{q}^{\dag}(\boldsymbol{x}_{\Gamma_0}, t)$, which is shown at the midplane ($\theta =0$).}
\label{fig:DoD_Schematic}
\end{figure}

Equation (\ref{eq: measurementVariation_SpatialInnerProd}) gives the conventional forward perspective of measurement sensitivity, one that is easily understood but computationally inefficient. For every possible initial perturbation, $\delta \boldsymbol{q}(\boldsymbol{x},0)$, or boundary disturbance, $\delta \boldsymbol{c}(\boldsymbol{x}_{\Gamma},t)$, a forward evolution determines the resulting measurement variation. This forward interpretation is shown in figure \ref{fig:DoD_Schematic}(a). Adopting this approach to fully characterize a sensor would require a prohibitively expensive number of computations, since each state variable at every grid point in the domain at the initial time and at every point along the boundary for the full time horizon should be perturbed independently. The adjoint, back-in-time approach provides a much more computationally efficient formulation to fully characterize the sensitivity of a sensor. 

Applying the adjoint-duality property of the forward propagator to equation (\ref{eq: measurementVariation_SpatialInnerProd}), we obtain an equivalent expression for the measurement variation,
\begin{align} 
    \delta m &=  \left\langle \mathcal{L}^{\dag}(t_m,0) \left(\frac{\mathcal{D} \mathcal{M}}{\mathcal{D} \boldsymbol{q}}\right)_{t_m}, \delta \boldsymbol{q} (\boldsymbol{x}, 0) \right\rangle + \int_0^{t_m} \left\langle \mathcal{L}_{\Gamma}^{\dag}(t_m,s) \left(\frac{\mathcal{D} \mathcal{M}}{\mathcal{D} \boldsymbol{q}}\right)_{t_m},  \delta \boldsymbol{c} (\boldsymbol{x}_{\Gamma}, s) \right\rangle ds.  \label{eq: MeasurementVariationAdjoint1}
\end{align}
In equation (\ref{eq: MeasurementVariationAdjoint1}), $\mathcal{L}^{\dag}(t_2,t_1)$ is the adjoint propagator which marches the adjoint field backwards in time from $t = t_2$ to $t_1$. $\mathcal{L}_{\Gamma}^{\dag}$ is the corresponding adjoint boundary propagator. The adjoint initial condition at time $t = t_m$ is given by the measurement kernel, $\boldsymbol{q}^{\dag} (\boldsymbol{x},t_m) = \left(\mathcal{D} \mathcal{M}/\mathcal{D} \boldsymbol{q} \right)_{t_m}$, and thus depends on the measurement location and modality, which we choose to be wall-pressure sensors in this work. Equation (\ref{eq: MeasurementVariationAdjoint1}) can equivalently be written as,
\begin{align}
    \delta m &=  \left\langle \boldsymbol{q}^{\dag}(\boldsymbol{x}, 0), \delta \boldsymbol{q} (\boldsymbol{x}, 0) \right\rangle +  \int_0^{t_m} \left\langle \boldsymbol{q}^{\dag}(\boldsymbol{x}_{\Gamma}, s),  \delta \boldsymbol{c} (\boldsymbol{x}_{\Gamma}, s) \right\rangle ds.  \label{eq: MeasurementVariationAdjoint2}
\end{align}
Here, $\boldsymbol{q}^{\dag}(\boldsymbol{x},0)$ is the evolved adjoint field obtained by marching the adjoint field back in time using the adjoint propagator from $t_m$ to $0$. This term corresponds to the sensitivity to perturbations of the initial condition. Sensitivity to boundary disturbances is represented through $\boldsymbol{q}^{\dag}({\boldsymbol{x}_\Gamma},s)$, which is the evolved adjoint field at time $s$ restricted to the boundary. The inner product in the second term is taken only over the boundary.

Equation (\ref{eq: MeasurementVariationAdjoint2}) demonstrates our interpretation of the adjoint field as the sensor domain of dependence. Once we compute the back-in-time evolution of the adjoint field, we can determine how any potential small-amplitude boundary disturbance would impact the sensor by evaluating the inner product of the disturbance with the adjoint field at the inlet and integrating over time. Similarly, the impact of any perturbation to the initial condition can be obtained by evaluating the inner product of that perturbation with the evolved adjoint field over the domain at the corresponding time. This form allows us to evaluate the time-dependence, spatial support, and composition of disturbances that fall within the sensor DOD, and conversely those disturbances that fall outside the DOD. The adjoint perspective of sensor sensitivity is shown in figure \ref{fig:DoD_Schematic}(b). 
In this work we solve the discrete adjoint equations \citep{vishnampet2015_practical}, and thus agreement between the forward and adjoint interpretations of measurement sensitivity given by equation (\ref{eq: measurementVariation_SpatialInnerProd}) and equation (\ref{eq: MeasurementVariationAdjoint2}) is satisfied to machine precision.

%%%%%%% FIGURE 1 (Schematic) %%%%%%% 
%%%%%%%%%%%%%%%%%%%%%%%%%%%%%%%%%% 

%-------------------------------------------
\section{Geometry and base flow}\label{sec:flowConfig}
%-------------------------------------------

In order to evaluate the sensor sensitivity, we must first compute a base state. Here, we consider two base states with different lengths of the separation bubble to assess how the extent of separation influences sensor sensitivity. The first is a steady laminar base flow, while the second is the mean flow reported in the data assimilation study by \citet{Morra_coneflare}. The flow parameters correspond to the experiment by \citet{butler2022_coneflare}, and the relevant dimensional parameters are given in table \ref{tab:referenceQuantities}. Full details of the numerical procedure used to obtain the base states can be found in \citet{Morra_coneflare}.

\begin{figure*}
\centering
\includegraphics[width=0.5\textwidth]{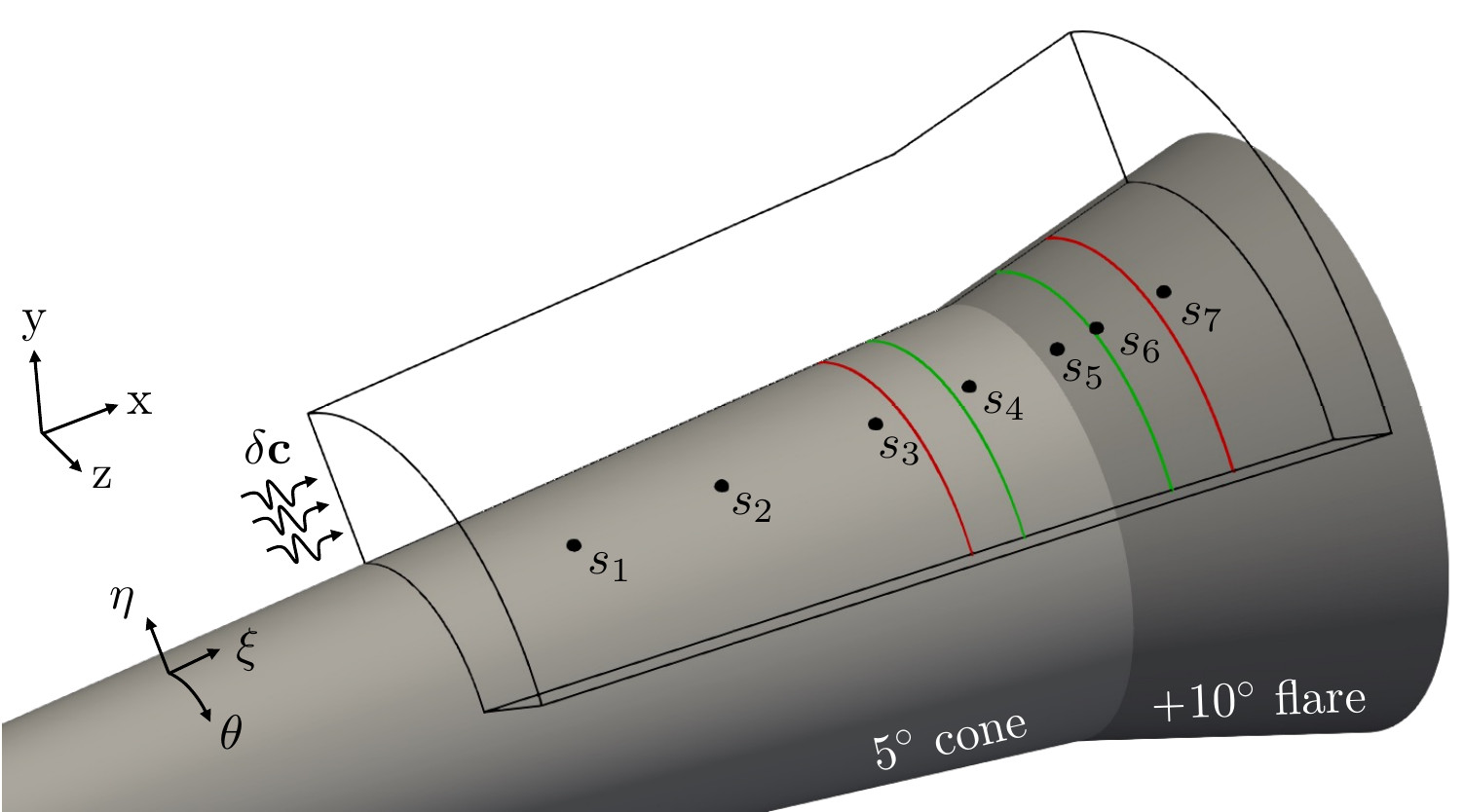}
\caption{The computational domain for the cone-flare geometry. The black circles represent the seven sensor locations. The red lines mark the separation and reattachment points for the laminar base state. The green lines mark the same for the mean-flow base state. The Cartesian (x,y,z) and cone-aligned ($\xi, \eta, \theta$) coordinate systems are marked. Disturbances, $\delta \boldsymbol{c}$, may be prescribed at the inflow.}
\label{fig:Computational_Domain}
\end{figure*}

The geometry of interest is a sharp cone with $5^{\circ}$ half-angle and $+10^{\circ}$ flare. The surface is instrumented with wall-pressure sensors, and we consider the first seven sensors from the experiment. The location of these sensors is given in table \ref{tab:sensorLocations}. Our computational domain starts downstream of the cone tip, which is a common strategy used in the study of disturbance evolution for similar geometries \citep{Li2010_DNS_hypersonic_BL, Hader_Fasel_2019}. The top of the domain lies just below the leading-edge shock, and in the azimuthal direction the domain spans $90^{\circ}$. This azimuthal extent is larger than that used in the previous data-assimilation effort by \citet{Morra_coneflare}, and is chosen to be sufficiently wide such that the adjoint field has no meaningful interactions with the edge of the domain. The geometry, sensor locations, and computational domain are shown in figure \ref{fig:Computational_Domain} . 

%%%%%%% FIGURE 2 (Computational domain) %%%%%%% 
%%%%%%%%%%%%%%%%%%%%%%%%%%%%%%%%%% 

The base states are obtained by solving the Navier-Stokes equations (\ref{eq:NonlinearOperator}). At the wall, no-slip and isothermal boundary conditions are enforced. The wall temperature is fixed at $T^{\star}_w = 300 [K]$, similar to the experiment. Periodicity is enforced at the azimuthal boundaries. The wall recovery temperature is given by $T^{\star}_r = T^{\star}_e(1+ \sqrt{Pr} \frac{\gamma-1}{2} M_e^2)$ such that the wall temperature ratio is $T^{\star}_w/T^{\star}_r = 0.39$. The wall is considered cold, which is known to promote the growth of Mack’s second-mode instability and suppress the growth of first-mode instability \citep{mack1984LST}. Linear stability analysis on the upstream boundary layer confirms that the second mode is unstable and the first mode is stable in our case.

\begin{figure*}
\centering
\includegraphics[width=\textwidth]{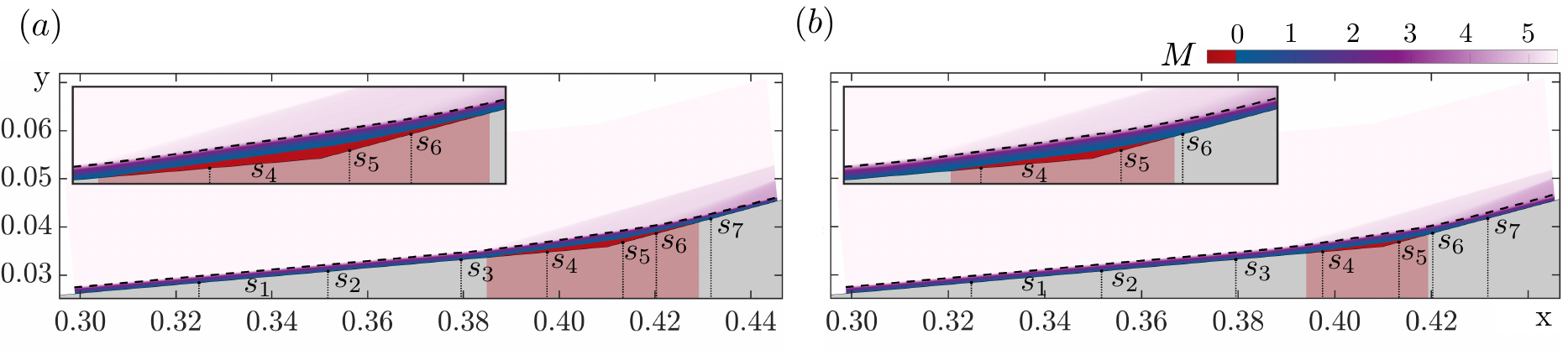}
\caption{The two base states of interest. (a) The laminar base state taken at the azimuthal midplane ($\theta$ = 0), shown using the streamwise Mach number with sensor locations overlaid. The red shading on the cone-flare body marks the extent of the separated region. The black dashed line is the boundary-layer edge, $\delta_h$. The location of the separation and reattachment shocks are visible in the Mach number contours. A magnified view of the recirculation bubble is shown in the inset, with the reverse-flow region clearly identifiable. (b) Same as (a) but for the mean flow from the assimilation performed by \citet{Morra_coneflare} of the experimental measurements. }
\label{fig:Baseflow}
\end{figure*}

Figure \ref{fig:Baseflow}(a) shows the laminar state. This flow is established by solving the Navier-Stokes equations in time with a laminar inflow (i.e. without any inlet disturbances) to a steady state. The contours of the local Mach number reveal the formation of a separation and reattachment shock. A separation bubble forms due to the adverse-pressure gradient induced by the shock impinging on the boundary layer. The boundary-layer edge, $\delta_h$, is calculated as the wall-normal location where the total enthalpy is $99.5\%$ of the free-stream value, which is a common criterion used in hypersonic flows \citep{Gupta1990}. The separation and reattachment locations are calculated as the points where the wall shear stress changes sign, and the separation bubble appears in the Mach contours as the region of reverse flow. 
The locations of separation and reattachment for the base states and the experiment are reported in table \ref{tab:separationLocations}.
Here and in subsequent figures, the red region on the surface of the geometry marks the extent of the separation bubble. 

Figure \ref{fig:Baseflow}(b) shows the mean flow that was computed by \citet{Morra_coneflare}, who performed data assimilation to predict the flow over the cone-flare geometry, which reproduces the wall-pressure data from the experiments by \citet{butler2022_coneflare}. In their work, the inflow condition is a superposition of a laminar state and a spectrum of time-dependent instability waves.
The spectra of these waves were optimized to ensure that the downstream flow matched both the frequency content and the overall intensity of the wall-pressure fluctuations measured at the experimental sensor locations.
The mean flow was computed by averaging the resulting unsteady flow evolution in time and in the azimuthal direction. The separation location of the mean flow is in good agreement with the experimentally reported result. The reattachment location of the mean flow does not fall within the experimental uncertainty. This disagreement is likely influenced by the highly unsteady and azimuthally varying character of reattachment \citep{Li_Streaks_2022}. Averaging the assimilated flow can obscure these variations, and they also complicate experimental estimates of the reattachment location.

\begin{table}
    \centering
    \begin{tabular}{l@{\hspace{3em}}l@{\hspace{3em}}l}
        &  Separation ($x_{w,s}$) & Reattachment ($x_{w,r}$) \\[0.4em] 
        
        Laminar  & $0.385$  & $0.429$  \\
        Mean & $0.394$ & $0.419$  \\
        Experiments   & $0.396\,\pm\,0.003 $ & $0.428\,\pm\,0.003$ \\
    \end{tabular}
    \caption{Location of separation and reattachment for the two base states and the experiment. Base-state locations are determined from changes in sign of the wall shear stress, while experimental values correspond to the approximate locations identified from sudden changes in slope of the pseudo-streamline profiles \citep{butler2022_coneflare}.} 
    \label{tab:separationLocations}
\end{table}

%%%%%%% FIGURE 3 (Base states) %%%%%%% 
%%%%%%%%%%%%%%%%%%%%%%%%%%%%%%%%%% 

While the two base states that we consider share qualitative similarities, the positions of the separation and reattachment shocks are shifted in the two cases. Specifically, the separation bubble is appreciably smaller in the mean flow from the data assimilation, 
and as a result the boundary-layer profiles downstream of reattachment also differ between the laminar and mean base states. Such differences in the base state are expected to alter the growth of instability waves \citep{park2019jfm}. We will show in \S\ref{sec:BoundaryLayerSensitivity} that these differences in the base flow result in different sensor sensitivity for sensors placed within and downstream of separation. The separation length is calculated as the difference of the Cartesian wall locations of separation and reattachment, $L_{\text{sep}} = x_{w,r} - x_{w,s}$, where $x_{w,s}$ and $x_{w,r}$ are the wall locations of separation and reattachment respectively. For the laminar flow, the separation length is $L_{\text{sep}} = 0.044$, while the separation length in the mean flow from the assimilation study is $L_{\text{sep}} = 0.025$. This difference is consistent with prior work that demonstrated that the presence of low-amplitude noise at the inflow shrinks the separation bubble \citep{Prasad2025_InfluenceOfFreeStreamDist, Lugrin_2021_cylinderFlare}.

%-------------------------------------------
\section{Results}\label{sec:Results}
%-------------------------------------------

The wall-pressure signal measured at a sensor location is the culmination of remote disturbances that evolve before reaching the sensor. If the sensor location is changed, different physical mechanisms can dominate the measured signal. As a result, the sensor DOD can vary depending on the sensor placement in the flow. Using the theoretical formulation developed in \S\ref{sec:sensorDOD}, we evaluate the sensor sensitivity at the first seven sensor location in the experiments by \citet{butler2022_coneflare}, which were used in the data-assimilation effort by \citet{Morra_coneflare}.

The sensitivity of the experimental pressure probes is evaluated by performing an adjoint computation starting from the measurement kernel given by equation (\ref{eq:MeasurementKernel}) at each sensor location.
Note that the measurement kernel (\ref{eq:MeasurementKernel}) depends on the base-state variables at the sensor location. As such, the adjoint initial condition varies with sensor position. The adjoint operator also depends on the base-state variables, and thus the evolution of the DOD hinges on the forward base state resulting in potentially different sensitivities for sensors placed at the same location for the laminar and mean base states. 

\begin{figure*}
\centering
\includegraphics[width=\textwidth]{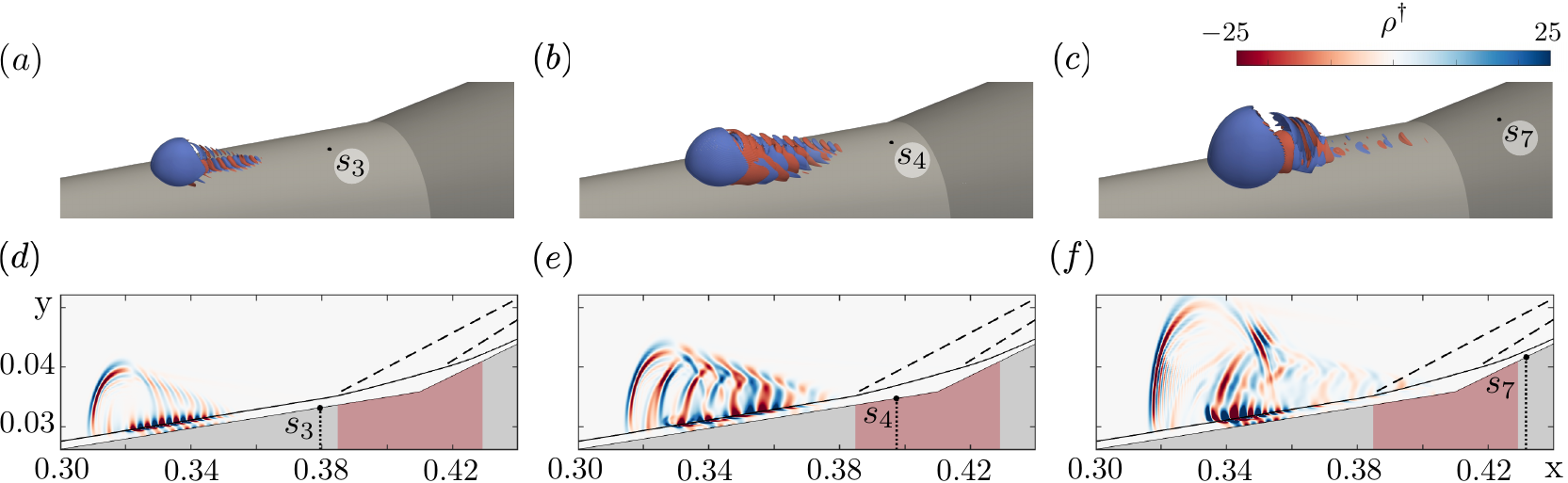}
\caption{Instantaneous snapshots of the $\rho^{\dag}(\boldsymbol{x}, t_0)$ field for the laminar base state. (\textit{a}) Isosurfaces of the adjoint field evolved backward in time from sensor $s_3$ corresponding to $t_m - t_0 = 1.11 \times 10^{-2}$. (\textit{b})  The adjoint field from sensor $s_4$ corresponding to $t_m - t_0 = 1.33 \times 10^{-2}$. (\textit{c})  The adjoint field from sensor $s_7$ corresponding to $t_m - t_0 = 1.78 \times 10^{-2}$. (\textit{d-f}) The two-dimensional fields extracted at the midplane ($\theta = 0$) of the full fields. The black solid line marks the boundary layer edge ($\delta_h$) and the dashed line marks the separation and reattachment shocks.}
\label{fig:Evolved_Fields}
\end{figure*}

To highlight how the sensor DOD depends on sensor location, in figure \ref{fig:Evolved_Fields} we plot instantaneous snapshots of the adjoint density fields and a two-dimensional slice at the midplane for sensors $s_3$, $s_4$, and $s_7$ for the laminar base state. Sensor $s_3$ is placed within the attached boundary layer, and its DOD qualitatively resembles that of a sensor in a flat-plate boundary layer \citep{wang2025DOD}. There is a distinct adjoint wave packet near the boundary-layer edge and an adjoint acoustic mode that propagates into the free stream. Sensor $s_4$ is placed within the separation bubble. In this case, the boundary-layer adjoint wavepacket is elongated and the free-stream wave is modified. We will demonstrate in \S\ref{sec:BoundaryLayerSensitivity} that this change in wavepacket shape is associated with an important change in the spectral makeup of the adjoint field, or the sensitivity of the sensor to different perturbation frequencies. The free-stream portion passes through the separation shock, which causes the shape of the adjoint field to be distorted. Sensor $s_7$ is placed after reattachment and has a distinctly different free-stream structure. Both the separation and reattachment shocks are upstream of $s_7$, and thus both influence the free-stream DOD. 

%%%%%%% FIGURE 4 (Instant fields) %%%%%%% 
%%%%%%%%%%%%%%%%%%%%% 

%-------------------------------------------
\subsection{Free-stream sensitivity in the presence of shocks} \label{sec:FreestreamSensitivity}
%-------------------------------------------
In the forward problem, \citet{Kovasznay1953TurbulenceIS} showed that in the inviscid limit, disturbances governed by the linearized equations can be decomposed into three fundamental modes: acoustic, entropic, and vortical. These modes can be amplified and generated across a shock \citep{mckenzie1968_interaction, cook2022}. The inviscid equations are self-adjoint, and therefore in the free stream the adjoint field can also be decomposed into adjoint acoustic, entropic, and vortical modes. Correspondingly, these adjoint modes are also amplified and generated when they traverse shocks. Thus, the free-stream DOD for pressure sensors placed downstream of shocks is no longer purely acoustic, but instead has contributions from acoustic, entropic, and vortical adjoint modes which explains the distinct structures observed in the free-stream DOD of sensors $s_4$ and $s_7$. The wavenumber is also modified across the shock, which further contributes to the different free-stream shapes. While this behavior can be observed for the free-stream DOD of $s_4$, which is placed just downstream of the separation shock, it is significantly more pronounced for $s_7$ which is downstream of both the separation and reattachment shocks. 

\begin{figure*}
\centering
\includegraphics[width=\textwidth]{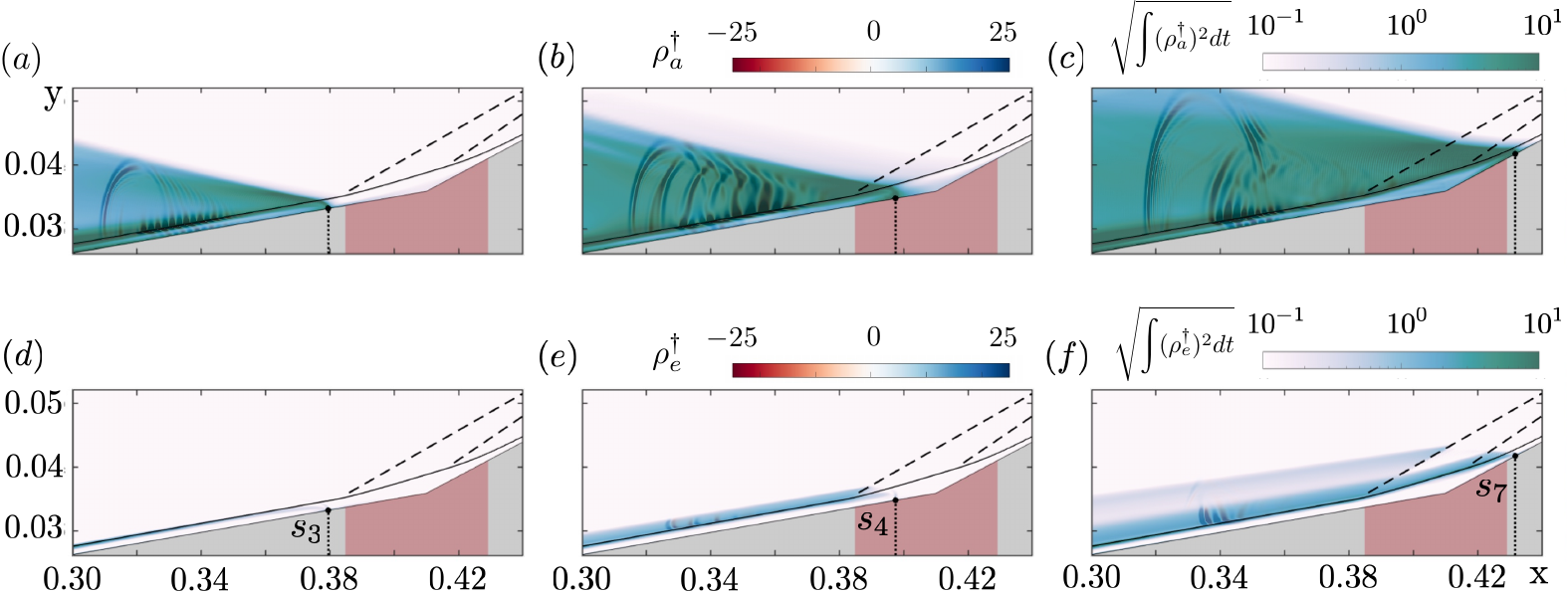}
\caption{The energy in the acoustic ($\rho^{\dag}_a$) and entropic ($\rho^{\dag}_e$) adjoint fields for the laminar base state integrated in time showing free-stream sensitivity. (\textit{a}), (\textit{b}), and (\textit{c}) show the result of integrating the acoustic component of the $\rho^{\dag}$ field corresponding to sensor $s_3$, $s_4$, and $s_7$ respectively. The matching instantaneous field from figure \ref{fig:Evolved_Fields} is also decomposed into its acoustic component and plotted. The black solid line marks the boundary layer edge ($\delta_h$) and the dashed line marks the separation and reattachment shocks.
(\textit{d}), (\textit{e}), and (\textit{f}) show the result of integration of the entropic component.}
\label{fig:Integrated_Sensitivity}
\end{figure*}

The adjoint density, $\rho^{\dag}$, provides an illustrative example because in the inviscid limit it can be directly decomposed into the sensitivities to acoustic disturbances, $\rho^{\dag}_a = p^{\dag}/a^2$, and to entropic ones, $\rho^{\dag}_e = \rho^{\dag} - \rho^{\dag}_a$. 
In figure \ref{fig:Integrated_Sensitivity}, the instantaneous $\rho^{\dag}$ fields from figure \ref{fig:Evolved_Fields} are decomposed into the acoustic and entropic components. Overlaid on each of the instantaneous fields is the associated time-integrated energy over the full adjoint backward time horizon. In the top row ($a$-$c$), the adjoint acoustic sensitivity field propagates upstream with a shape consistent with acoustic radiation. As a result, the downstream sensors have a larger spatial support than the upstream sensors because there is more space for acoustic propagation to occur. The adjoint acoustic fields are also amplified as they pass through the respective shocks, making the downstream sensors more sensitive to free-stream acoustic disturbances. The bottom row ($d$-$f$) shows the behavior of the entropic components. Sensor $s_3$ has no significant free-stream entropic sensitivity. However, $s_4$ and $s_7$ have sensitivity upstream of the shock due to the generation of entropic sensitivity modes as the adjoint field passes through the shock. 
For $s_7$, two distinct entropic sensitivity regions are visible: A lower region, closer to the boundary-layer edge, is generated by the reattachment shock and subsequently amplified by the separation shock. A second, higher region is generated directly by the separation shock and exists only upstream of that shock. Vortical sensitivity modes are similarly generated across the shocks, but do not lead to a meaningful contribution to the $\rho^{\dag}$ field.

%%%%%%% FIGURE 5 (Integreated freestream decomposition) %%%%%%% 
%%%%%%%%%%%%%%%%%%%%% 

\begin{figure*}
\centering
\includegraphics[width=\textwidth]{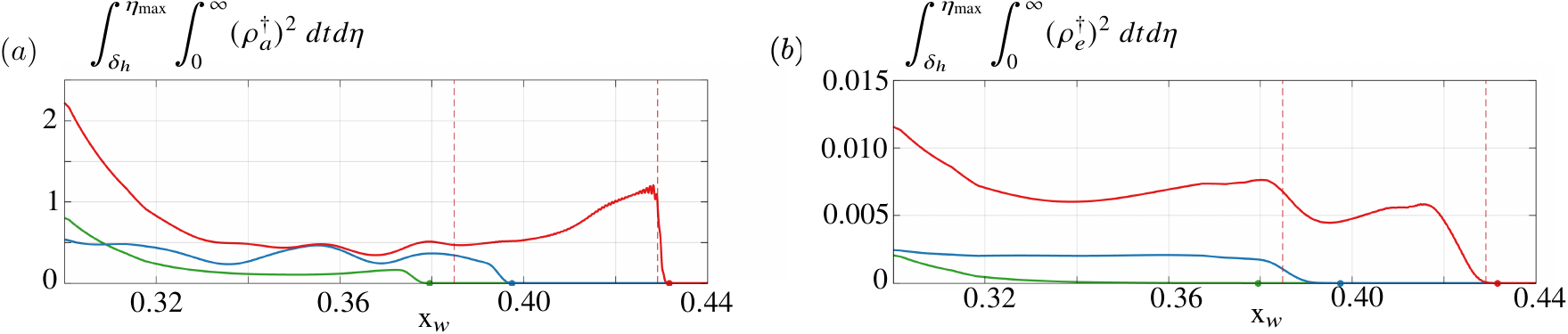}
\caption{Integration of the of $(\rho^{\dag}(\boldsymbol{x}, t_0))^2$ in time and in $\eta$ from $\delta_h$ to top of the computational domain demonstrating how the amount of energy in each mode evolves upstream above the boundary layer edge. (a) Results for the acoustic component, $\rho^{\dag}_a$, for the adjoint fields corresponding to $s_3$ (green), $s_4$ (blue), and $s_7$ (red). The solid dots on the horizontal axis represent the sensor locations. Vertical red dashed lines denote the wall locations of separation and reattachment. (b) Same as (a) but for the entropic component, $\rho^{\dag}_e$. }
\label{fig:Freestream_qualitative}
\end{figure*}

These effects are further quantified in figure \ref{fig:Freestream_qualitative}, where we integrate the energy in $\rho_a^{\dag}$ and $\rho_e^{\dag}$ at the midplane from the boundary-layer edge to the top of the computational domain. In figure \ref{fig:Freestream_qualitative}(a), the acoustic component is examined. There is a rapid increase immediately upstream of each of the sensors, demonstrating that an acoustic disturbance incident in the vicinity of the sensor location can have a significant impact on the measurement. Sensor $s_7$ in particular has a large jump, because the reattachment shock just upstream of $s_7$ amplifies the adjoint acoustic sensitivity. Further upstream, the amplitudes are nearly constant with slight increases near the wall-location of separation corresponding to the amplification across the separation shock. Near the inflow, the magnitude increases significantly because free-stream disturbances introduced farther upstream can excite boundary-layer instability waves that amplify substantially before they are measured.
In figure \ref{fig:Freestream_qualitative}(b), the entropic component is examined. The curve corresponding to $s_7$ has appreciable increases in entropic energy near the separation and reattachment points. Because the separation and reattachment locations on the wall lie close to the shock-impingement points, they indicate the general vicinity of the corresponding shocks in the free stream and thus entropic sensitivity is generated near these points. Generation of entropic sensitivity can also be identified for $s_4$ near the separation shock. Near the inflow, an increase in sensitivity is again featured in the entropic fields, similar to the acoustic fields, due to the growth of instability waves that are excited sufficiently upstream of the measurements.

%%%%%%% FIGURE 6 (Qualitative freestream) %%%%%%% 
%%%%%%%%%%%%%%%%%%%%% 

The fact that sensors downstream of shocks have sensitivity to both free-stream acoustic and entropic modes underscores an important consideration when solving inverse problems in flows with shocks: the solutions are not necessarily unique. For example, if a downstream acoustic disturbance is measured by a single pressure sensor, in most cases it is impossible to discern if this downstream acoustic signal is the result of an upstream acoustic wave that was amplified across the shock or an upstream entropic/vortical disturbance that generated a downstream acoustic signature across the shock. This inherent ambiguity highlights the importance of identifying not just one possible source, but the complete set of disturbances capable of producing the observed measurement. Our adjoint-based approach is particularly valuable here, as a single calculation identifies all possible disturbances that could produce an identical measurement.

%-------------------------------------------
\subsection{Spectral and spatial structure of boundary-layer sensitivity} \label{sec:BoundaryLayerSensitivity}
%-------------------------------------------

\begin{figure*}
\centering
\includegraphics[width=0.95\textwidth]{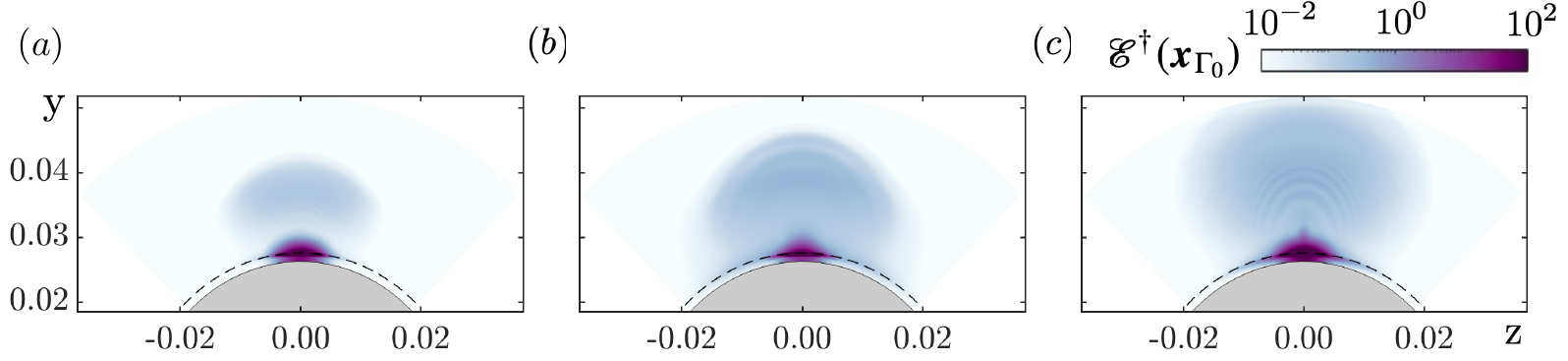}
\caption{The adjoint energy for the laminar base state integrated over time at the computational inflow. (\textit{a}-\textit{c}) corresponds to sensors $s_3$, $s_4$, and $s_7$ respectively. The dashed line marks the boundary layer edge ($\delta_h$) at the inflow. }
\label{fig:Azimuthal_Sensitivity}
\end{figure*}

Disturbances within the boundary layer can grow before they are measured, and as a result they have a large impact on the characterization of the sensitivity of wall-pressure sensors. This sensitivity is captured by the adjoint field, which carries energy in each state variable, representing the sensor's sensitivity to perturbations in that variable.
In simulations, boundary-layer disturbances are often prescribed at the inflow and subsequently propagated downstream, representing oncoming disturbances in high-speed flow environments. We focus on the sensitivity to such disturbances, and thus concentrate our analysis to the second term in equation (\ref{eq: MeasurementVariationAdjoint2}). As we are interested in sensitivity to inflow disturbances, we restrict our analysis to the inflow boundary, $\Gamma_0 \subset \Gamma$. The measurement variation due solely to inflow disturbances is given by, 
\begin{align}
    (\delta m)_{\boldsymbol{c}} &=  \int_0^{t_m} \left\langle \boldsymbol{q}^{\dag}(\boldsymbol{x}_{\Gamma_0}, s),  \delta \boldsymbol{c} (\boldsymbol{x}_{\Gamma_0}, s) \right\rangle ds.  \label{eq: MeasurementVariationInflow}
\end{align}
The sensitivity to inflow perturbations is then represented by the back-in-time evolution of the adjoint field, restricted to the inflow.
A measure of the local energy in the adjoint field at each time and spatial location at the inflow is given by,
\begin{align}\label{eq:localPhysicalEnergy}
    \varepsilon^{\dag}(\boldsymbol{x}_{\Gamma_0},t) = [\boldsymbol{q}^{\dag} (\boldsymbol{x}_{\Gamma_0},t)]^{\top} \boldsymbol{\Xi}  [\boldsymbol{q}^{\dag} (\boldsymbol{x}_{\Gamma_0},t)].
\end{align} 
Integrating this quantity over time then gives the total energy of the adjoint field as a function of spatial location on the inflow plane,
\begin{align}\label{eq:localPhysicalEnergyIntegrated}
    \mathscr{E}^{\dag}(\boldsymbol{x}_{\Gamma_0}) = \int\varepsilon^{\dag}(\boldsymbol{x}_{\Gamma_0},t) ~dt.
\end{align} 
In figure \ref{fig:Azimuthal_Sensitivity}, we plot the result of the time integration at the inflow for the adjoint fields corresponding to experimental sensors $s_3$, $s_4$, and $s_7$. For each of the sensors, the sensitivity is concentrated within the boundary layer and is significantly localized in the azimuthal direction. This pattern underscores the importance of including multiple azimuthal sensors in an experimental campaign to maximize the combined DOD. The free-stream sensitivity discussed in \S\ref{sec:FreestreamSensitivity} can be seen here and the shape in the free stream is driven by acoustic propagation, but the boundary-layer sensitivity dominates due to the growth of boundary layer modes that are unstable upstream of a measurement.

%%%%%%% FIGURE 7 (Integrated at inflow) %%%%%%% 

Upstream of separation, the forward dynamics within the boundary layer  are dominated by linear instability modes \citep{Fedorov2011_AnnualReview, mack1984LST}. External disturbances transfer energy to these modes via boundary-layer receptivity mechanisms \citep{Fedorov2001_Prehistory}, such that at our streamwise inflow position the relevant quantity is the energy in these modes. Each mode corresponds to a specific frequency-azimuthal wavenumber pair, and we rewrite our expression for measurement sensitivity given by equation (\ref{eq: MeasurementVariationInflow}) in spectral form to determine the sensitivity to modes of a specific frequency:
\begin{equation}\label{eq: MeasurementSensitivitySpectral}
    (\delta m)_{\boldsymbol{c}} = \int \left \langle \hat{\boldsymbol{q}}^{\dag}(\boldsymbol{x}_{\Gamma_0}, f), \delta \hat{\boldsymbol{c}}(\boldsymbol{x}_{\Gamma_0}, f)  \right\rangle d f.
\end{equation}
The corresponding form of equation (\ref{eq:localPhysicalEnergy}) from the spectral perspective for the local energy at each spatial location and in each frequency is then given by,
\begin{equation}\label{eq:localSpectralEnergy}
    \epsilon^{\dag}(\boldsymbol{x}_{\Gamma_0}, f^{\star}) = [\hat{\boldsymbol{q}}^{\dag}(\boldsymbol{x}_{\Gamma_0}, f^{\star} )]^{\mathsf{H}} \Xi [\hat{\boldsymbol{q}}^{\dag}(\boldsymbol{x}_{\Gamma_0}, f^{\star} )]  , 
\end{equation}
where $f^{\star}$ is the dimensional frequency. 

The sensitivity to boundary-layer disturbances is evaluated by integrating this quantity over the subdomain, ${\Gamma}_{0,\delta_h} \subset \Gamma_0$, defined as
the portion of the inflow plane restricted to the boundary-layer region. This
subdomain extends from the wall to the boundary-layer edge in the wall-normal
direction and retains the full spanwise extent in $\theta$. The sensitivity to boundary-layer inflow disturbances is given by,
\begin{equation}\label{eq:localSpectralEnergyIntegrated}
    \mathcal{E}^{\dag}(f^{\star}) = \int_{{\Gamma}_{0,\delta_h}} \epsilon^{\dag}(\boldsymbol{x}_{\Gamma_0}, f^{\star}) ~d \boldsymbol{x}.
\end{equation}
Evaluating equation (\ref{eq:localSpectralEnergyIntegrated}) at each frequency gives the sensitivity of the sensor to boundary-layer disturbances of that frequency.  

\begin{figure*}
\centering
\includegraphics[width=\textwidth]{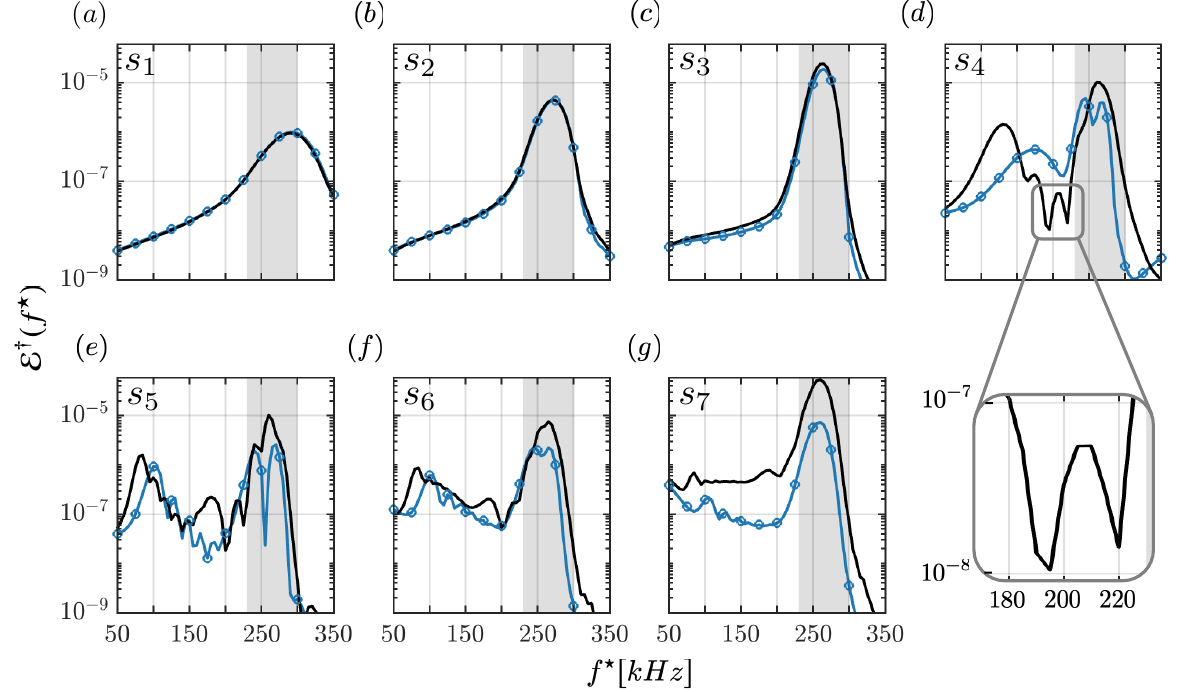}
\caption{Sensitivity to boundary-layer disturbances at the inflow, for each experimental sensor location. Black solid curves correspond to the laminar base state. Blue solid curves with circle markers correspond to the mean-flow base state. Gray regions highlight the unstable frequencies at the inflow, according to LST. ($a$-$g$) Results correspond to sensors $s_1$-$s_7$ respectively. A local region of low sensitivity is also highlighted for $s_4$.}
\label{fig:Inflow_Sensitivity_Spectra}
\end{figure*}

The sensitivity of each sensor to the inflow is reported in figure \ref{fig:Inflow_Sensitivity_Spectra} as a function of frequency, for both the laminar and mean base states. The gray regions represent the unstable frequencies at the inflow, calculated using LST. These unstable frequencies correspond to the second-mode frequency band, which is known to be the dominant instability in attached hypersonic boundary layers. The first mode is found to be stable at the inflow, which is expected for higher Mach number flows over cold walls. 

%%%%%%% FIGURE 8 (Inflow sensitivty) %%%%%%% 
%%%%%%%%%%%%%%%%%%%%% 

For both base states, the sensors in the upstream attached boundary layer ($s_1$-$s_3$) have the same inflow-sensitivity profiles. This agreement is not surprising, because the laminar and mean base states are almost indistinguishable upstream of separation. For these sensors, each profile has a single peak which falls within the range of unstable frequencies at the inflow. As the sensors are placed further downstream, the peak sensitivity to the inflow increases and shifts to slightly lower frequencies. This increase is consistent with the behavior of unstable disturbances in the forward problem in the attached boundary layer, which grow exponentially as they travel downstream. The range of unstable frequencies also shifts lower at downstream locations in the forward problem. 

For the sensors placed within separation, the behavior is more complex. In the laminar case, sensors $s_4$-$s_6$ are within separation. For the mean-flow case, while $s_4$ and $s_5$ remain within separation, $s_6$ is located immediately downstream of the reattachment point. The sensitivity profiles for these sensors exhibit a second peak at lower frequencies, which suggests that sensors placed within separation are more attuned to low-frequency upstream disturbances that are undetected by the sensors in the upstream attached region. Furthermore, the sensitivity spectra are different for the laminar and mean-flow base states, with the secondary peak centered at a different frequencies. The two base states have different separation lengths, which result in noticeable differences in the sensitivity profiles for sensors placed within separation. Interestingly, there are also specific frequencies where the sensitivity is significantly reduced, despite the sensor being sensitive to the surrounding frequencies. An example of this can be seen for $s_4$ placed in the laminar base state and is highlighted in figure \ref{fig:Inflow_Sensitivity_Spectra}. Between the two high-sensitivity regions centered around 130 [kHz] and 260 [kHz], there are also two low-sensitivity regions centered around 195 [kHz] and 220 [kHz]. This implies that inflow disturbances at these frequencies are effectively undetectable by the sensor. This behavior is explored in more detail in \S\ref{sec:Separation_Sensitivity}. 

In both flow cases, $s_7$ is placed within the reattached boundary layer. The sensor inflow-sensitivity profiles recover the strong peak at higher frequencies associated with the second-mode frequency band. However, low-frequency inflow sensitivity still persists downstream of reattachment, such that the profiles for the sensors in the reattached boundary layer differ noticeably from those in the pre-separation flow. In addition, although the shapes of the sensitivity profiles are similar, in the laminar flow case the energy is appreciably higher. This quantitative difference is due to the laminar flow having a thinner boundary layer post reattachment, which changes the unstable frequencies and the growth rates \citep{Fedorov2011_AnnualReview}.

\begin{figure*}
\centering
\includegraphics[width=\textwidth]{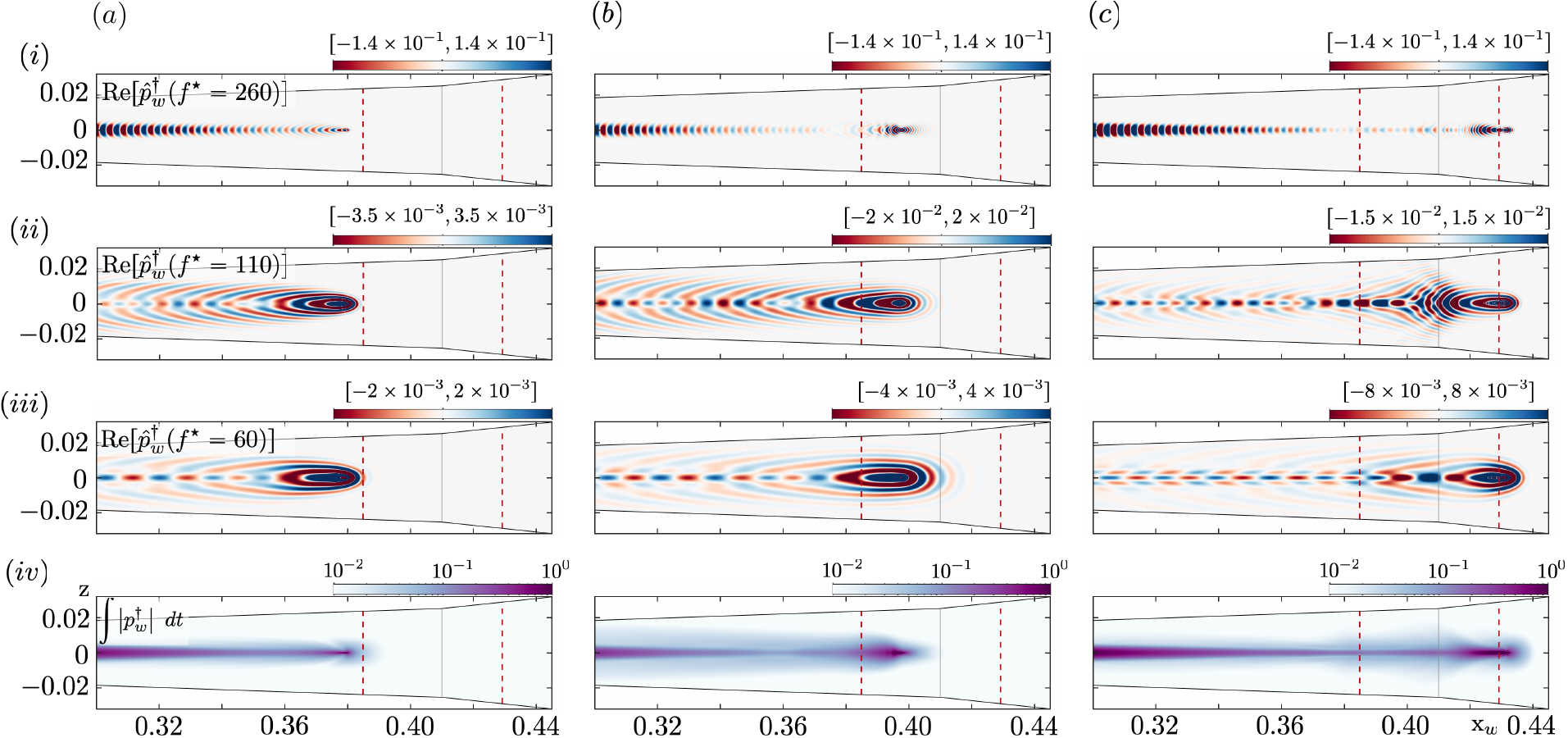}
\caption{The real component of the $\hat{p}^{\dag}$ Fourier mode at the wall for the laminar base state for $(i)$ $f^{\star}$ = 260 [kHz], $(ii)$ 110 [kHz], and $(iii)$ 60 [kHz]. $(iv)$ the $p^{\dag}$ field integrated over time along the wall. The red dashed lines mark the separation and reattachment locations. The light gray line marks the cone-flare junction. ($a$-$c$) corresponds to $s_3$, $s_4$, and $s_7$ respectively. }
\label{fig:FourierModes}
\end{figure*}

To further explore the sensitivity to boundary-layer disturbances, in figure \ref{fig:FourierModes} we plot the decomposition of the adjoint pressure signal at the wall into Fourier components for the laminar base state. We consider low, intermediate, and high-frequency components, which each have distinct behavior. These Fourier components are plotted for $s_3$, $s_4$, and $s_7$ to demonstrate how the sensor location relative to separation changes the sensitivity.

%%%%%%% FIGURE 9 (Fourier modes) %%%%%%% 
%%%%%%%%%%%%%%%%%%%%% 

The top row (figure \ref{fig:FourierModes}$(i)$) is the high-frequency component, which corresponds to $f^{\star}$ = 260 [kHz]. These Fourier modes are primarily 2D, and exhibit very weak spanwise variation. There is significant growth in amplitude starting from separation and moving upstream towards the inflow. For $s_7$, the sensitivity is constant throughout separation with some local amplitude modulation. This behavior is consistent with sensor sensitivity to second-mode instabilities from the forward problem.

The third row (figure \ref{fig:FourierModes}$(iii)$) is the low-frequency component, which corresponds to $f^{\star}$ = 60 [kHz]. For each of the three sensors, the low-frequency Fourier mode is oblique. The amplitude is also near constant in the upstream boundary layer. $s_7$ exhibits two unique features due to its location downstream of reattachment. The first is that the contours become saturated within separation, signifying that the sensitivity grows within separation but is subsequently attenuated further upstream. The second is that the oblique pattern is distinct from that reported for $s_3$ and $s_4$. Specifically, $s_3$ and $s_4$ are sensitive to disturbances with similar dominant azimuthal wavenumbers, while $s_7$ is sensitive to disturbances with a higher dominant azimuthal wavenumber. The behavior for each of the sensors is consistent with sensitivity to first-mode instabilities. 

The second row (figure \ref{fig:FourierModes}$(ii)$) is the mid-frequency component, which corresponds to $f^{\star}$ = 110 [kHz]. The structure of these modes contains elements of both the low- and high-frequency behaviors, with both 2D and oblique contributions. The Fourier mode corresponding to $s_7$ is most interesting, where a Y-shape pattern is observed within separation just downstream of the corner with upstream branching. The shape of the mode can be directly related to the behavior of disturbances in the forward problem. \citet{Novikov_wavetrain} investigated the forward evolution of disturbance wave trains from a localized source in Mach 5.373 flow over a compression corner, where they observed a Y-shape pattern that is a horizontally mirrored version of figure \ref{fig:FourierModes}$(c.ii)$. The adjoint mode that we report reflects our sensitivity perspective, which demonstrates how a sensor could detect an incoming forward disturbance, potentially at a displaced spanwise position, and that has a Y-branching pattern near the corner thus impinging on the sensor.

In the last row (figure \ref{fig:FourierModes}$(iv)$) the time integrated signal of $|\rho^{\dag}|$ is plotted, which captures the Fourier modes over all of the frequencies. For all three sensors, the response is dominated by two-dimensional components with weak spanwise spreading, which are associated with high-frequencies. This is consistent with the larger amplitudes observed in the high-frequency contours (figure \ref{fig:FourierModes}$(i)$) relative to the mid- and low-frequency contours (figure \ref{fig:FourierModes}$(ii-iii)$). The integrated signals show significant growth from the separation point to the inflow, consistent with the unstable nature of the corresponding forward second-mode disturbances in this region. These observations indicate that high-frequency second-mode disturbances provide the dominant contribution to the measured signal, explaining the azimuthal localization observed in figure \ref{fig:Azimuthal_Sensitivity}. Sensors $s_4$ and $s_7$ are placed downstream of separation and demonstrate additional sensitivity that spreads in the spanwise direction, reflecting additional sensitivity to lower-frequency disturbances.

\begin{figure*}
\centering
\includegraphics[width=\textwidth]{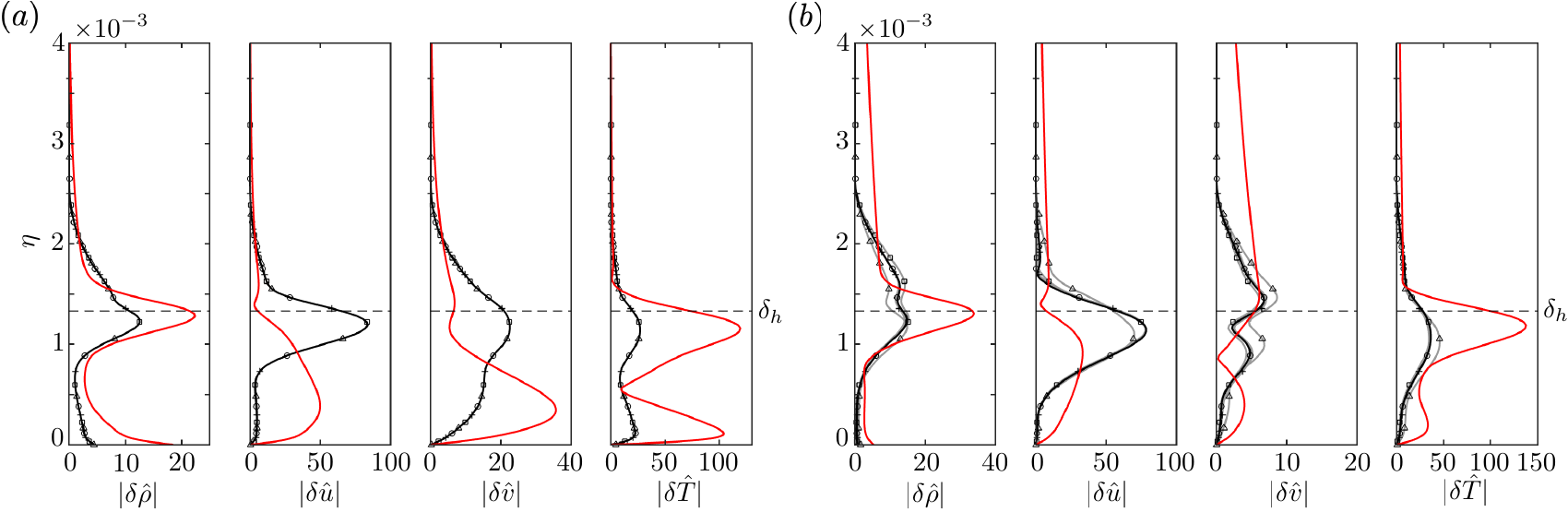}
\caption{Comparison of the normalized mode shapes at the inflow (red) obtained from LST solver and (black) from the adjoint simulations. (a) The mode shapes for $f^{\star}$ = 260 [kHz]. Markers denote the profiles obtained from adjoint simulations corresponding to different sensor locations: ($\triangle$) $s_3$, ($\square$) $s_4$, ($+$) $s_5$, ($\circ$) $s_6$, (solid line) $s_7$. Both the forward and adjoint mode shapes are normalized to unit energy according to Chu's energy norm \citep{chu1965_energy}. The horizontal dashed line marks the boundary layer height at the inflow. (b) The mode shapes for $f^{\star}$ = 85 [kHz].}
\label{fig:ModeShapeComparison}
\end{figure*}

It is important to note that while the frequencies for which the sensors exhibits the most appreciable sensitivities align well with the unstable frequencies from forward LST, the adjoint does not simply reproduce the unstable LST mode. Rather, the adjoint sensitivity results encapsulate the superposition of all possible forward modes that can influence the measurement. In figure \ref{fig:ModeShapeComparison}, we compare the unstable 2D mode calculated from forward LST and the adjoint sensitivity profiles for various sensors, at the inflow, each normalized to unit energy using the energy norm given by equation (\ref{eq:innerProd2}). To distinguish the sensitivity associated with boundary-layer disturbances from free-stream ones, a smooth wall-normal cosine window was applied to the adjoint profiles. The window was unity from the wall to the boundary-layer edge, $\eta=\delta_{h}$, smoothly applied between $\delta_{h}$ and $2\delta_{h}$, and zero for $\eta \ge 2\delta_{h}$. This preserves the boundary-layer and edge-region structure of the adjoint while suppressing sensitivity supported in the outer free stream. 

In figure \ref{fig:ModeShapeComparison}(a), we compare the profiles for $f^{\star}$ = 260 [kHz]. At the inflow, this frequency is unstable. The forward LST mode, plotted in red, has significant differences from the adjoint mode shapes, plotted in black, both in terms of the spatial support and the distribution of energy among the different variables. Interestingly, the adjoint mode shapes obtained from calculations corresponding to sensors $s_3$-$s_7$ collapse on top of each other when normalized to unit energy. We note that in figure \ref{fig:Inflow_Sensitivity_Spectra}, these sensors all have sensitivity to this frequency. In figure \ref{fig:ModeShapeComparison}(b), we compare the profiles for $f^{\star}$ = 85 [kHz]. At the inflow this frequency is stable, and we choose the least stable discrete mode from the LST calculation. Again, the forward and adjoint mode shapes differ significantly. However, not all of the adjoint mode shapes collapse on top of each other. Specifically, within the boundary layer the adjoint mode shape corresponding to $s_3$ differs from the other profiles, and based on figure \ref{fig:Inflow_Sensitivity_Spectra} $s_3$ does not have significant sensitivity to this frequency. 

Comparison of the forward and adjoint mode shapes highlights another important fact: the adjoint sensitivity field does not trivially identify the most unstable forward disturbance, but is rather the optimal disturbance from the perspective of the sensor, and can only be expressed as a superposition of many forward modes. This disturbance exploits modal and non-modal amplification to yield the largest variation in the sensor signal per unit disturbance energy \citep{Schmid_NonModal}. Thus, the adjoint captures important information about the sensor sensitivity that would be challenging to obtain from the forward perspective alone.  
Here too we should recall the efficiency of the adjoint.  Rather than compute multiple forward solutions to identify the optimal inflow disturbance to influence the sensor, we perform one adjoint computation. The impact of any forward inflow disturbance on the sensor is a simple inner product, $(\delta m)_{\boldsymbol{c}} = \int_0^{t_m} \langle \boldsymbol{q}^{\dag}(\boldsymbol{x}_{\Gamma_0},s), \delta \boldsymbol{c}(\boldsymbol{x}_{\Gamma_0},s) \rangle dt$, and the adjoint field itself is the optimal such disturbance from the measurement standpoint ,
\begin{align}\label{eq:optimalPerturb}
    \max_{||\delta \boldsymbol{c}(\boldsymbol{x}_{\Gamma_0},t)||_{\Xi} =1} \Big[ (\delta m)_{\boldsymbol{c}} \Big]&= \max_{||\delta \boldsymbol{c}(\boldsymbol{x}_{\Gamma_0},t)||_{\Xi} =1} \left[\int_0^{t_m} \left\langle \boldsymbol{q}^{\dag}(\boldsymbol{x}_{\Gamma_0},s), \delta \boldsymbol{c}(\boldsymbol{x}_{\Gamma_0},s)\right\rangle ds \right] \nonumber \\
    &= \int_0^{t_m} \left\langle \boldsymbol{q}^{\dag}(\boldsymbol{x}_{\Gamma_0},s), \boldsymbol{q}^{\dag}(\boldsymbol{x}_{\Gamma_0},s) \right\rangle ds.
\end{align}

%%%%%%% FIGURE 10 (Mode Shape Comparison) %%%%%%% 
%%%%%%%%%%%%%%%%%%%%% 

%-------------------------------------------
\subsection{Sensitivity and disturbance dynamics within separation} \label{sec:Separation_Sensitivity}
%-------------------------------------------

The sensitivity behavior for sensors within the separation region motivates a more detailed investigation. To examine how this sensitivity varies with sensor location, a large number of adjoint calculations are required. Performing these calculations in the full three-dimensional domain is computationally prohibitive. We therefore adopt a quasi-2D framework by modifying the measurement kernel (\ref{eq:MeasurementKernel}). Rather than consider a localized wall-pressure sensor, we define a line sensor in the azimuthal direction at the streamwise location of interest. The resulting adjoint solution is azimuthally invariant and therefore isolates the sensitivity to two-dimensional inflow disturbances. While this formulation does not capture the full three-dimensional structure of the low-frequency disturbances identified above, it retains the low-frequency sensitivity associated with sensors in the separation region and provides an efficient framework to characterize such sensors. By performing adjoint calculations with the initial adjoint pulse placed at fixed streamwise locations throughout the separated region, as well as immediately upstream and downstream of the separation bubble, we quantify how the sensitivity depends on sensor location within separation. The results can then be interpreted with the aid of the forward perspective, in order to establish the relationship between the sensor sensitivity and the underlying disturbance dynamics within and around separation. 

%-------------------------------------------
\subsubsection{Emergence of low-sensitivity zones within the separation bubble }\label{sec:lowSensitivityRegions}
%-------------------------------------------

\begin{figure*}
\centering
\includegraphics[width=\textwidth]{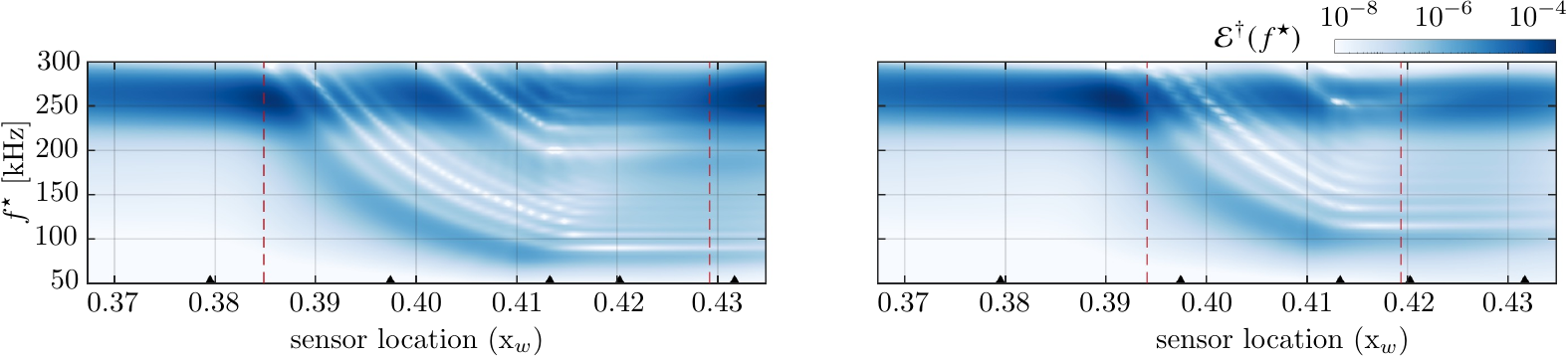}
\caption{Contours of the sensitivity to inflow boundary-layer disturbances as a function of sensor location and disturbance frequency. White regions represent inflow disturbance frequencies that are undetected at the corresponding sensor location. Black triangles along the horizontal axis are the positions of sensors $s_3$-$s_7$ in the experiment. Vertical dashed red lines are the wall locations of separation and reattachment. (Left) Laminar; (Right) mean-flow base states.}
\label{fig:Separation_deadzones}
\end{figure*}

The adjoint sensitivity framework is applied to a range of sensor locations within and around the separation bubble. The contours in figure \ref{fig:Separation_deadzones} show the energy spectra of the sensor sensitivity to inflow disturbances. The horizontal axis is the sensor location, but the contours represent how well disturbances of different frequencies at the inflow plane can be detected by a sensor placed at the corresponding downstream location. The figure reinforces the behavior observed in \S\ref{sec:BoundaryLayerSensitivity} for the discrete experimental sensors. For sensors placed upstream of separation, the second-mode frequency band dominates the sensitivity. For sensors placed within separation, sensitivity to lower inflow frequencies emerges, with the dominant low-frequency range shifting lower as the sensor location moves further downstream. Interestingly, this low-frequency sensitivity persists downstream of reattachment, which is also reflected in the results for experimental sensor $s_7$ shown in figure \ref{fig:Inflow_Sensitivity_Spectra}. In the mean-flow base state, separation occurs farther downstream compared to the laminar case, and as such the sensitivity to low frequencies at the inflow also starts farther downstream. This result further highlights the importance of the separation bubble length when characterizing sensor sensitivity. 

%%%%%%% FIGURE 11 (Deadzones) %%%%%%% 
%%%%%%%%%%%%%%%%%%%%% 

Figure \ref{fig:Separation_deadzones} reveals an interesting trend in the sensitivity to inflow disturbances by sensors within separation. There are combinations of inflow frequencies and sensor locations where the sensitivity drastically declines, which are the white curved regions in figure \ref{fig:Separation_deadzones}. A sensor placed at one of these locations will be almost completely insensitive to any inflow disturbance of the corresponding frequency, regardless of its modal composition or the distribution of its energy among the flow variables. However, these regions of low sensitivity do not just appear at low frequencies, they also appear for higher frequencies that correspond to unstable modes at the inflow. Because the adjoint analysis captures all possible upstream disturbances, this result implies that any superposition of forward modes at these frequencies will still be nearly undetected by the sensor. Again, the sensor locations with low sensitivity change for the laminar and mean-flow base states due to the different lengths of their respective separation bubbles. 

Thus, placing sensors within separation is both necessary and challenging. Sensors within separation are required to estimate the upstream lower-frequency disturbances that are relevant for the separation bubble physics. However, they can also completely miss certain upstream disturbances if the wall-pressure probes are placed in the above-mentioned low-sensitivity zones. To understand the origin of these zones, we next examine the corresponding forward evolution of inflow disturbances and their dynamics within the separation bubble.

%-------------------------------------------
\subsubsection{Excitation of higher-order acoustic modes within the separation bubble} \label{sec:separationForwardDyanmics}
%-------------------------------------------

Within the attached boundary layer, the stability properties are well studied. Second-mode instabilities dominate and are associated with a range of high frequencies which shift lower with downstream distance. First-mode instabilities are stable, which is expected for a cold wall. Upstream and away from separation, the boundary layer is close to parallel, and thus LST methods can be used to study these stability properties in the attached boundary layer. However, the separation bubble is highly non-parallel, and thus the assumptions of traditional LST methods are violated which makes the study of disturbance growth more challenging.

To study the evolution of inflow disturbances as they are propagated downstream through separation, we adopt the same quasi-2D framework and perform a forward simulation of the linearized Navier-Stokes equations (\ref{eq:LinearOperatorEqn}). The inflow perturbations are prescribed to be the adjoint inflow-sensitivity profiles from sensor $s_7$. Recall that this adjoint is the optimal inflow disturbance that maximizes the variation in the sensor signal (\ref{eq:optimalPerturb}). 
The adjoint field from $s_7$ is chosen because $s_7$ has broad inflow sensitivity across a wide frequency range. Figure \ref{fig:ModeShapeComparison} demonstrated that the boundary-layer adjoint profiles at the inflow corresponding to different sensor locations collapse to the same normalized profile if the sensors have meaningful sensitivity to disturbances of that frequency at the inflow. Therefore, the adjoint profiles corresponding to $s_7$ approximately capture the normalized optimal disturbance profile within the boundary layer for all of the relevant wall locations because $s_7$ has broad sensitivity.
For sensor locations that have insignificant inflow sensitivity to certain frequencies, the corresponding adjoint profiles do not collapse to the $s_7$ profile, but the adjoint analysis shows that there is no profile that would result in a significant measurement and therefore using the $s_7$ profiles is still a reasonable choice.
These adjoint fields contain all possible forward modes that can influence the sensors signal, not just the most unstable/least stable LST modes which are traditionally used in forward simulations. Once this inflow condition is evolved using the forward, linearized Navier-Stokes equations, we can adopt conventional approaches for their analysis. For example, using spectral analysis in time, we can isolate different frequencies and examine their spatial structure.  

\begin{figure*}
\centering
\includegraphics[width=\textwidth]{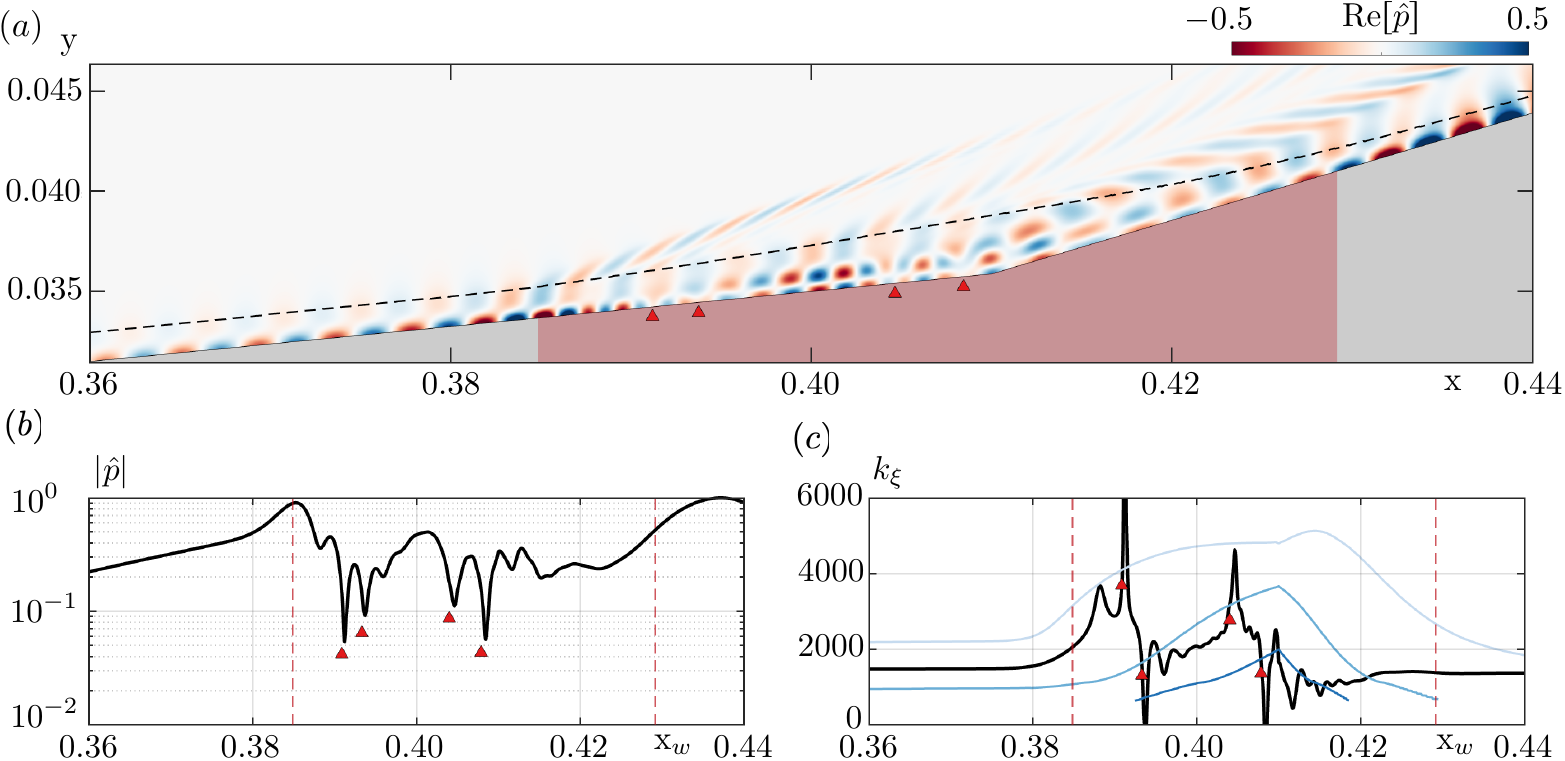}
\caption{Analysis of the forward linear evolution of the $f^{\star}$ = [260kHz] disturbance on the laminar base flow using the calculated adjoint profile from sensor $s_7$ as the inflow forcing. The red triangles denote common points of interest across the subfigures. (\textit{a}) The real part of the pressure Fourier mode in space with the dashed black line marking the boundary layer edge. The amplitude is normalized by the max value along the wall. (\textit{b}) The amplitude of the wall pressure signal normalized by the max value. Red dashed lines represent the wall separation and reattachment locations.
(\textit{c}) The wavenumber (black) calculated from the simulation and (blue) from the dispersion relation given by \citet{Egorov2006_roundedCorner} for the discrete acoustic modes with $m = 0,1,2$ ordered from lightest to darkest. } 
\label{fig:Modes260}
\end{figure*}

The real part of the pressure Fourier mode for $f^{\star}$ = 260 [kHz] is plotted in figure \ref{fig:Modes260}(a). Upstream of separation and downstream of reattachment, we observe the familiar single-cell structure associated with Mack's second-mode instability. The cells grow in amplitude as they travel downstream, consistent with the unstable growth behavior expected for second modes. Since the inflow disturbance was the adjoint field of sensor $s_7$, at this frequency we expect an energetic response at the sensor location ($x_w= 0.4317$) which is consistent with the figure. However, we will here focus on the disturbance behavior within separation, which will be informative in understanding that sensors at particular locations within separation can have weak sensitivity to $f^{\star}$ = 260 [kHz]. Within separation, the pressure disturbance exhibits local regions of higher and lower values. The high amplitude regions coincide with the formation of multi-cell structures associated with higher-order acoustics. For the 260 [kHz] case, we observe the formation of one-, two-, and three-cell structures within separation. These multi-cell structures were observed by \citet{Egorov2006_roundedCorner} on a Mach 5.373 compression corner, where the authors connected the number of cell structures to the excitation of higher acoustics. \citet{Balakumar_2005} studied the same compression corner case and similarly observed that second-mode disturbances that enter the separation bubble become higher acoustic modes within separation before transitioning back to second-mode disturbances downstream. More recently, \citet{Caillaud_Comp_ConeCylinderFlare} studied a cone-cylinder-flare geometry where they speculated about the presence of higher Mack modes within the separation bubble. We observe that in the regions between these cell structures, the amplitude of the disturbance goes towards zero, which indicates that the transition between excited higher acoustics within separation is associated with the low-sensitivity regions discussed in the previous section.

%%%%%%% FIGURE 12 (260kHz behavior) %%%%%%% 
%%%%%%%%%%%%%%%%%%%%% 

In figure \ref{fig:Modes260}(b), we explicitly plot the wall amplitude. For the 260 [kHz] case, there are four distinct local regions where the wall amplitude goes towards zero. Comparison with the contour plot shown in \ref{fig:Modes260}(a) demonstrates that these local regions of low amplitude coincide directly with the transition regions between distinct cell structures. In figure \ref{fig:Modes260}(c) we plot the wavenumber, which is obtained from the temporal Fourier analysis of the wall-pressure signal by calculating the derivative of the phase angle between the real and imaginary parts of the signal, following the procedure of \citet{MA_ZHONG_2003}. Let the phase angle be denoted by $\psi$, then the wall-tangential wavenumber is given as
\begin{equation}
    k_{\xi} = \frac{\partial \psi}{\partial \xi}.
\end{equation}
Here, we note that this procedure is only valid if the local solution is dominated by a single mode.
We observe that the local regions where the amplitude goes towards zero also coincide with extrema in the wavenumber plot. Away from these locations, a single mode clearly dominates and there is a well-defined wavenumber. However, in the transition region between cell structures there is no longer a single dominant mode, and the wavenumber is not well-defined leading to the extrema observed. 

\begin{figure*}
\centering
\includegraphics[width=\textwidth]{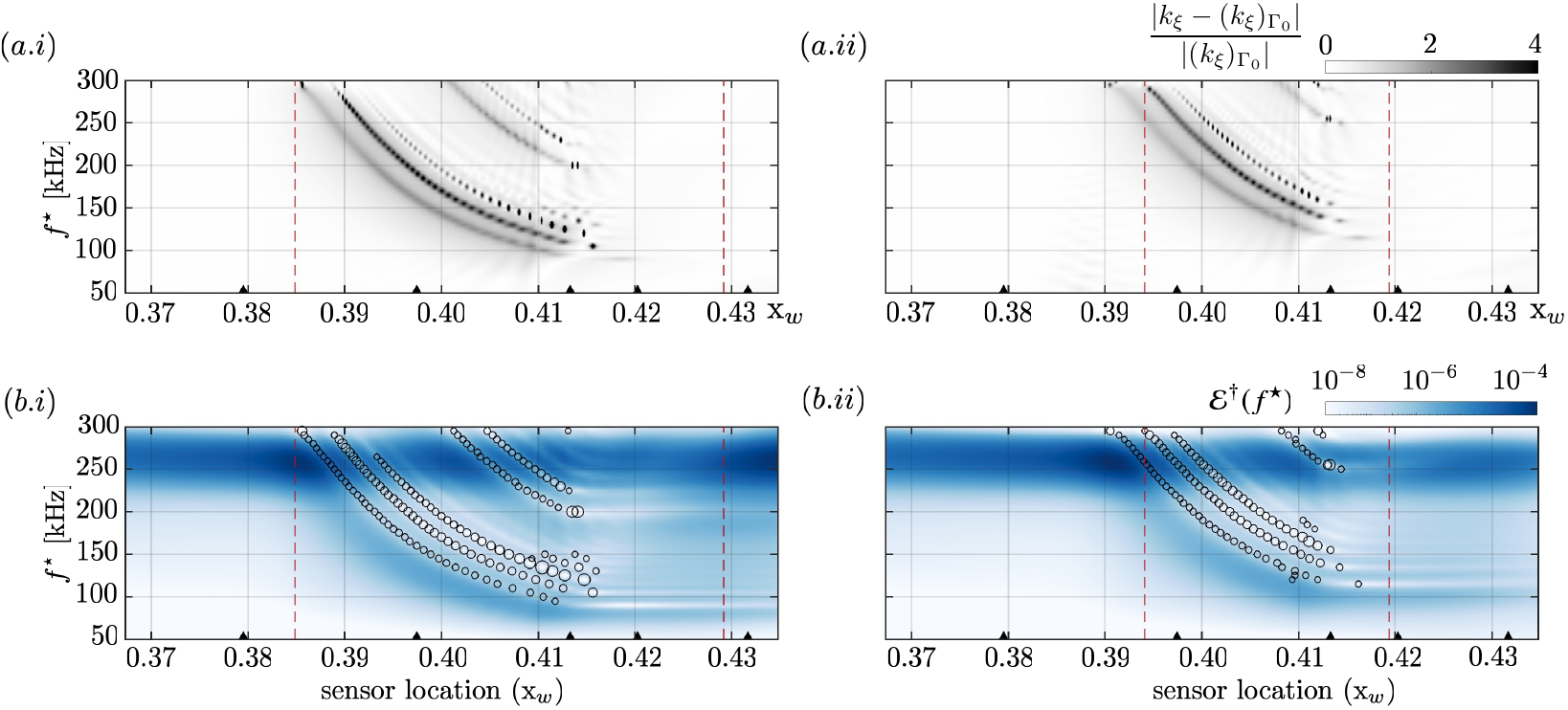}
\caption{(a) Amplitude of normalized wavenumber of the forward evolution as a function of wall location and frequency. Black triangles along the horizontal axis are the positions of $s_3$-$s_7$ in the experiment. Vertical dashed red lines are the wall locations of separation and reattachment. (b) Figure \ref{fig:Separation_deadzones} with the local maxima of the wavenumber extracted from (a) overlaid in black circles showing strong agreement between the locations of low sensitivity in the adjoint problem and the wavenumber extrema in the forward problem. Circle size is proportional to the magnitude of the maxima. (i) Laminar and (ii) mean-flow base states.}
\label{fig:Wavenumber_peaks}
\end{figure*}

To explore the connection between local wavenumber and low-sensitivity regions, we repeat this procedure for all of the frequencies of interest. The results are plotted in figure \ref{fig:Wavenumber_peaks}(a), where the wavenumber is normalized by the wavenumber at the inflow. In figure \ref{fig:Wavenumber_peaks}(b), the results from figure \ref{fig:Separation_deadzones}  are overlaid with the locations of the wavenumber maxima, marked by black circles which are sized proportional the the magnitude of the maxima. These results show that the low-sensitivity regions directly coincide with local extrema in the calculated wavenumber. Thus, one possible mechanism behind the appearance of low-sensitivity regions is the transition between higher acoustic modes which are excited within separation. It is important to note that the wavenumber results are again obtained through analysis of the forward evolution of the adjoint inflow-sensitivity profiles from sensor $s_7$ and the results are used to explain the behavior of the other sensors. However, as noted above, this is a reasonable choice because $s_7$ is sensitive to inflow disturbances across a wide frequency range and therefore captures the relevant profiles for the other sensors as well. Additional calculations performed with inflow-sensitivity profiles from other sensors demonstrate the same wavenumber maxima in the same locations.

%%%%%%% FIGURE 13 (Wavenumber peaks) %%%%%%% 
%%%%%%%%%%%%%%%%%%%%% 

While previous studies have begun to explore the presence of higher acoustic modes within separation, most of these studies are focused on the higher-frequency ranges associated with Mack's second-mode instability in attached hypersonic boundary layers. However, experimental measurements have shown that pressure spectra for sensors placed within separation have substantial energy in lower frequencies, as demonstrated in recent studies by \citet{butler2022_coneflare} and \citet{Benitez_2023_PRF}. These observations are consistent with our result in \S\ref{sec:BoundaryLayerSensitivity}, which shows that sensors within separation have significant sensitivity to upstream low-frequency disturbances. Thus, it is worthwhile to also explore the formation of cell-structures for lower frequencies.

\begin{figure*}
\centering
\includegraphics[width=\textwidth]{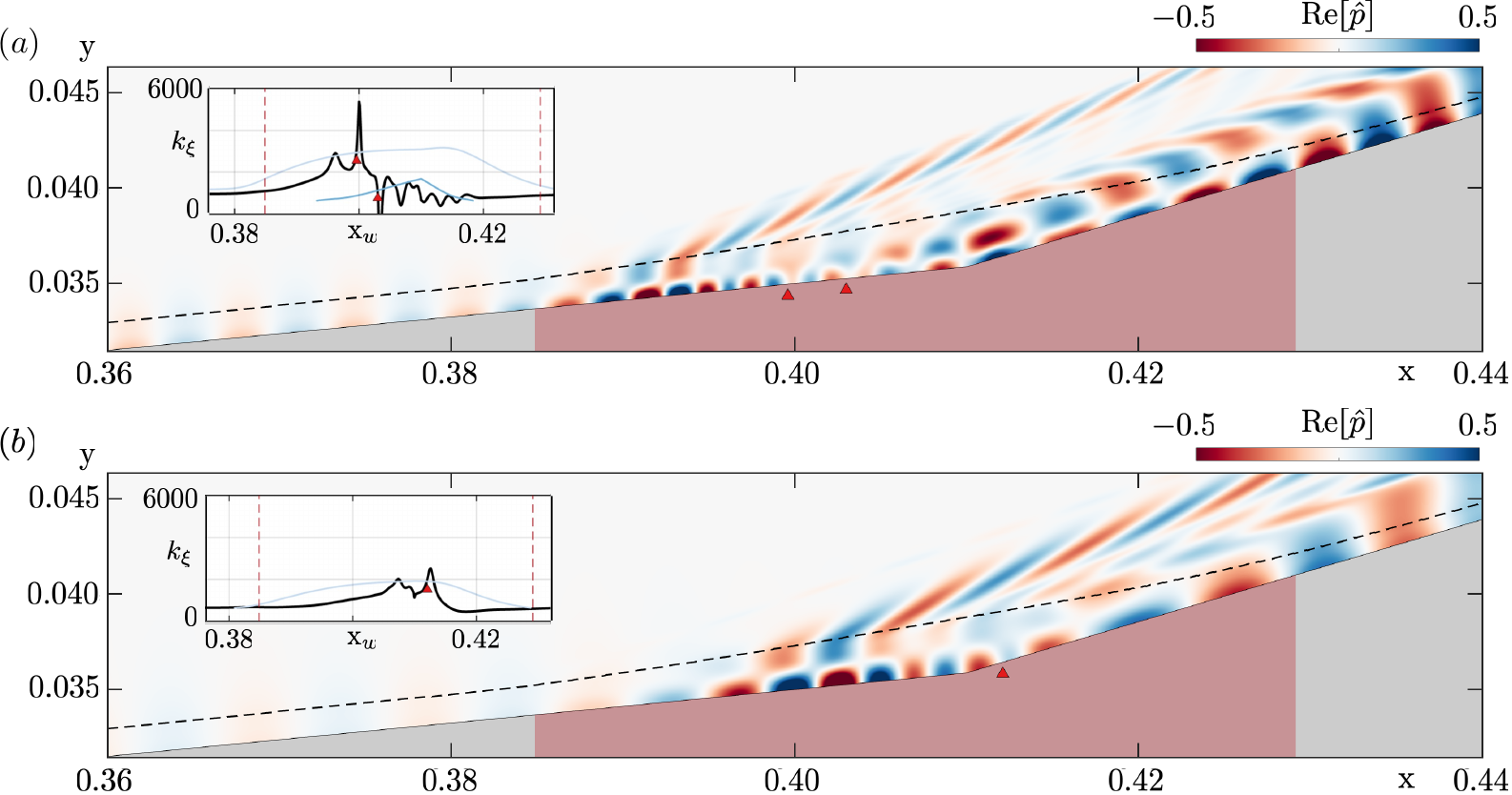}
\caption{Analysis of the forward linear evolution of the (a) $f^{\star}$ = [170kHz] and (b) $f^{\star}$ = [110kHz] disturbances on the laminar base flow using the calculated adjoint profile from sensor $s_7$ as the inflow forcing. The amplitude is normalized by the max value along the wall. The red triangles denote common points of interest with the inset and the dashed black line marks the boundary layer edge. The insets show the wavenumber (black) calculated from the simulation and (blue) from the dispersion relation given by \citet{Egorov2006_roundedCorner} for the discrete acoustic modes with $m = 0,1$ for $f^{\star}$ = [170kHz]  ordered from lightest to darkest and $m=0$ for $f^{\star}$ = [110kHz].}
\label{fig:Modes_170_110}
\end{figure*}

In figure \ref{fig:Modes_170_110}(a), we consider the frequency $f^{\star}$ = 170 [kHz]. 
The mode does not grow in the attached boundary layer, but is amplified appreciably when it passes into the separation bubble and forms a one-cell structure. Further downstream, a two-cell structure is also observed. There are two low-sensitivity regions, one corresponds to the transition between two distinct one-cell structures and the other corresponds to the transition between a one-cell and a two-cell structure. In contrast to the 260 [kHz] case, the disturbance exits the separation bubble with significantly higher amplitude than upstream of separation.
The $f^{\star}$ = 110 [kHz] case, plotted in figure \ref{fig:Modes_170_110}(b), shows similar behavior. Here, only a one-cell structure forms within separation and there is only one low-sensitivity region which is located between two distinct one-cell structures. The amplitude is again increased within separation, which persists downstream.  

%%%%%%% FIGURE 14 (170kHz and 110kHz behavior) %%%%%%% 
%%%%%%%%%%%%%%%%%%%%% 

The cell structures within the separation bubble can be interpreted as higher acoustic modes excited within an acoustic waveguide formed by the separated flow region. \citet{Gushchin_1989} established that, in supersonic boundary layers, an acoustic waveguide exists between the wall and the sonic line, where short-wave inviscid disturbances of acoustic nature propagate. Using the WKB method, they derived the approximate dispersion relation,
\begin{equation}
    I_m(\xi) = \frac{\pi}{4} + \pi m , \quad I_m(\xi) = (k_{\xi})_m \int_0^{y_a} \sqrt{\frac{(U_{\xi}-c_{\phi})^2}{a^2} - 1}  ~dy
\end{equation}
where $m = 0, 1, 2, \ldots$ corresponds to higher acoustic modes, $y_a$ is the height of the acoustic waveguide which satisfies $a (y_a)= c_{\phi} - U_\xi(y_a)$, $a$ is the local speed of sound, $U_{\xi}$ is the local velocity aligned with the wall-tangential coordinate, $k_{\xi}$ is the streamwise wavenumber, and $c_{\phi}$ is the phase speed. The phase speed at each frequency can be calculated from the wavenumber. Each mode corresponds to a characteristic number of cells in the wall-normal direction within the waveguide, with higher mode numbers corresponding to more cells. \citet{Egorov2006_roundedCorner} performed direct numerical simulations of disturbances in a compression corner with flow separation and demonstrated that the separation bubble excites these discrete acoustic modes. They showed that the integral $I_m(\xi)$ crossing the levels $\pi/4 + \pi m$ accurately predicts the resonant excitation of higher modes within the recirculation region, with the number of excited modes depending on the local acoustic waveguide height which changes with the separation bubble thickness. 

In figure \ref{fig:Modes260}(c) as well as the insets of figure \ref{fig:Modes_170_110}(a) and \ref{fig:Modes_170_110}(b), we compare the wavenumber $k_{\xi}$ numerically computed from the $I$-integral for discrete $m$ values at each wall location with the wavenumber calculated from the wall-pressure signal. The theoretical wavenumber calculated from the $I$-integral represents the wavenumber where we would expect the excitation of a higher acoustic mode. As the figure demonstrates, the excitation of acoustic modes within separation from the simulation agrees well with the theory. Extrema in the calculated wavenumber are observed immediately downstream of the intersection with the theoretical excitation wavenumber, further suggesting that these wavenumber extrema are due to the transition between acoustic modes present within the separated boundary layer. The low-sensitivity regions, where the wall-pressure amplitude approaches zero and the local wavenumber becomes ill-defined, mark the boundaries between distinct acoustic modes. Transitions between cell structures with the same number of cells are also observed, suggesting more complex interactions within the separation bubble. In all cases, these transition regions are characterized by amplitude minima and wavenumber extrema, indicating that the local solution is not dominated by a single wave. This point is consistent with the adjoint being a superposition of forward modes, whose relative contributions is such that the variation in the wall-pressure sensor signal is maximum.

Importantly, the excitation of higher acoustic modes within separation also provides a mechanism for the enhanced sensitivity to low-frequency inflow modes when the sensors are placed within separation. In the attached boundary layer upstream of separation, the acoustic waveguide is relatively thin. Disturbances at these lower frequencies are stable and do not experience significant amplitude growth. However, within the separation bubble, the waveguide thickens considerably due to the elevated relative sonic line. This expanded waveguide allows higher-order modes to be excited at these lower frequencies, leading to amplitude growth within the separation region. As such, wall-pressure sensors placed within separation can detect low-frequency disturbances that would not be measurable in the attached boundary layer upstream, and hence can be sensitive to variations in the inflow amplitude of these frequencies.  

\begin{figure*}
\centering
\includegraphics[width=\textwidth]{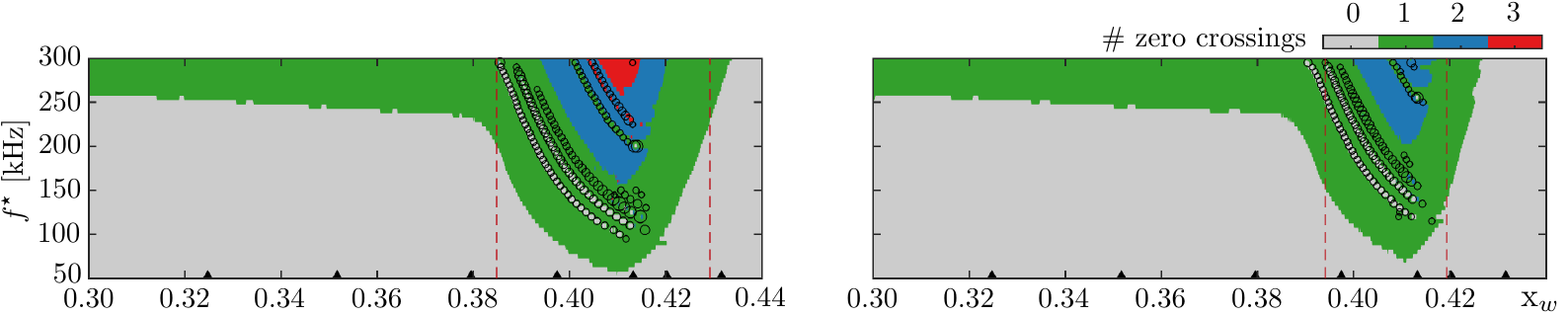}
\caption{The number of zero crossing counted in the wall-normal pressure profiles as a function of wall location and frequency. The red dashed vertical lines mark the wall separation and reattachment locations. The black triangles along the horizontal axis mark the locations of sensors $s_1$-$s_7$. (Left) Laminar; (Right) mean-flow base states. The locations of local maxima in the wavenumber curve from figure \ref{fig:Wavenumber_peaks}(a) are again overlaid with black circles. }
\label{fig:HigherModes}
\end{figure*}

To identify the excitation of higher acoustic modes within separation, we count the number of zero crossings in the wall-normal pressure disturbance profile at each streamwise location and frequency \citep[Chapter 4]{Jewell_PhDThesis}. Figure \ref{fig:HigherModes} presents a contour plot of the zero-crossing count as a function of frequency and streamwise wall location. Within the separation bubble, the number of zero crossings increases, indicating the excitation of higher acoustic modes. Notably, at lower frequencies higher-order modes appear within separation that are absent in the attached boundary layer upstream. The spatial extent over which these higher modes are excited coincides with the region of enhanced low-frequency sensitivity observed in figure \ref{fig:Separation_deadzones} for both the laminar and mean base flows. The alignment between the regions of enhanced low-frequency sensitivity and the regions where higher acoustic modes are excited at low frequency provides further evidence that the excitation of higher acoustic modes within separation is responsible for the emergence of sensitivity of wall-pressure measurements to low-frequency inflow disturbances.

%%%%%%% FIGURE 15 (Number zero crossings) %%%%%%% 
%%%%%%%%%%%%%%%%%%%%% 

%-------------------------------------------
\section{Conclusion}\label{sec:Conclusion}
%-------------------------------------------
Wall-pressure sensors are widely adopted for measurements in high-speed transitional flows, both in laboratory experiments and in flight. Data-assimilation (DA) can further the utility of these measurements, because these methods can extract additional information encoded in the sensor data about the preceding flow events that led to the measurement. Successful DA also yields non-intrusive access to the entire flow field far beyond the sensor spatio-temporal resolution. However, the success of DA methods is highly dependent on characteristics of the sensor, specifically its sensitivity to variations in the flow and ability to measure signal changes due to spatio-temporally remote events. The present study establishes a framework to investigate the sensitivity of wall-pressure sensors placed in high-speed flow, which can be used to characterize all possible disturbances that will influence a measurement, and those that will avoid detection. The framework was applied to Mach 6 flow over a cone-flare geometry, which has recently been studied both experimentally \citep{butler2022_coneflare} and through data-assimilation \citep{Morra_coneflare}. We then adopted this framework to characterize how sensor sensitivity is modified by shocks and separation, depending on the sensor's location relative to these features.

First, we investigated the sensitivity at the experimental sensor locations. Sensors placed in the upstream attached boundary layer have strong sensitivity to the inflow second-mode frequency band in the boundary layer and to acoustic disturbances in the free stream. 
For sensors placed within separation, additional sensitivity to low-frequency inflow disturbances arises, which was not observed for the upstream sensors. This low-frequency sensitivity persists for wall-pressure probes placed downstream of reattachment. In the free stream, the adjoint acoustic sensitivity was amplified and new entropic and vortical sensitivity modes were generated across the shock. The spatial structure of the sensitivity Fourier modes at high, medium, and low frequencies was examined, and the cumulative field was found to be highly localized in the azimuthal direction. 

To further assess the behavior within separation, a quasi-2D analysis was performed to directly characterize the impact of sensor location on the sensitivity spectra. This exercise further confirmed that sensitivity to inflow low-frequency disturbances emerges within separation, and that the length of the separation bubble has a significant influence on where this sensitivity manifests. Furthermore, this analysis revealed the presence of local low-sensitivity zones within separation where a sensor is almost completely insensitive to upstream disturbances of a certain frequency. The low-sensitivity regions are not restricted to low frequencies, and occur across the full range of frequencies at different locations. All together, these results highlight that placing sensors within separation is necessary to fully capture all of the relevant physics of the flow, but also challenging due to these low-sensitivity regions. 

A forward simulation was performed, where the inflow disturbance was prescribed as the adjoint sensitivity field from the wall-pressure sensor post reattachment. This disturbance is thus a superposition of various forward modes, and is optimal from the standpoint of maximizing the variation of the wall-pressure signature at the the sensor position and measurement time. We examined the flow dynamics near the regions within separation that sensors would exhibit low sensitivity to inflow disturbances. This simulation revealed the formation of cell structures within separation associated with higher-order acoustic modes, which are supported by the thickened acoustic waveguide in the separated region, consistent with structures observed previously by \citet{Egorov2006_roundedCorner}. The low-sensitivity zones coincide directly with the transition regions between distinct cell structures, where the local wavenumber becomes ill-defined. Higher-order acoustic modes are also excited at low frequencies, which explains the low-frequency sensitivity of sensors placed in separation.

This study underscores the importance of sensor domain of dependence and its implications for data assimilation which can only be successful if the measurements are sensitive to the relevant controls. For example, the data-assimilation effort by \citet{Morra_coneflare} found that sensors placed in separation were necessary for accurate estimation of the inflow disturbance spectra, but the reason for this requirement could not be determined. Our sensitivity analysis identified exactly the additional relevant controls that can be observed by utilizing sensors placed within separation. The adjoint sensitivity can also inform the design of measurements for the purpose of accurate DA, by maximizing the upstream space of disturbances that can be detected by a sensor. For example, the azimuthal support of the adjoint sensitivity fields directly determine the necessary azimuthal sensor spacing. Such information is also beneficial for the design of measurements, including for flight tests \citep{McKiernan_BOLT}. Future work should expand on the ideas presented here to formulate a framework for optimal sensor placement. The analysis here also assumed a steady base state, and future work should account for flow unsteadiness and, possibly, turbulence. 

\begin{bmhead}[Declaration of interests.]{The authors report no conflict of interest. }
\end{bmhead}

% Bibliography
\bibliographystyle{jfm}
\bibliography{refs}

\end{document}